\documentclass[twocolumn]{aastex701}
\usepackage{amssymb}

\usepackage{xcolor}
\usepackage{comment}
\usepackage{placeins}

\begin{document}

\title{Modeling JWST NIRCam Imaging Completeness for SKYSURF-IR}
\author[0009-0009-7696-9137]{Kamran Oskouie}
\affiliation{School of Earth and Space Exploration, Arizona State University, Tempe, AZ 85287-1404, USA}
\email{koskouie@asu.edu}

\author[0000-0003-3329-1337]{Seth H. Cohen}
\affiliation{School of Earth and Space Exploration, Arizona State University, Tempe, AZ 85287-1404, USA}
\email{seth.cohen@asu.edu}

\author[0000-0001-6650-2853]{Timothy Carleton}
\affiliation{School of Earth and Space Exploration, Arizona State University, Tempe, AZ 85287-1404, USA}
\email{tmcarlet@asu.edu}

\author[0000-0001-8156-6281]{Rogier A. Windhorst}
\affiliation{School of Earth and Space Exploration, Arizona State University, Tempe, AZ 85287-1404, USA}
\email{rogier.windhorst@asu.edu}

\author[0000-0003-1268-5230]{Rolf A. Jansen}
\affiliation{School of Earth and Space Exploration, Arizona State University, Tempe, AZ 85287-1404, USA}
\email{Rolf.Jansen@asu.edu}

\author[0000-0002-9895-5758]{S.\ P.\ Willner}
\email{swillner@cfa.harvard.edu}
\affiliation{Center for Astrophysics \textbar\ Harvard \& Smithsonian, 
60 Garden Street, Cambridge, MA, 02138, USA}

\author[0000-0002-6150-833X]{Rafael Ortiz III}
\affiliation{School of Earth and Space Exploration, Arizona State University, Tempe, AZ 85287-1404, USA}
\email{rortizii@asu.edu}

\author[0000-0003-1625-8009]{Brenda Frye}
\affiliation{Department of Astronomy/Steward Observatory, 933 N. Cherry Ave., Tucson, AZ 85721, USA}
\email{brendafrye@gmail.com}

\author[0009-0004-8596-6433]{Zachary Goisman}
\affiliation{School of Earth and Space Exploration, Arizona State University, Tempe, AZ 85287-1404, USA}
\affiliation{Elmore Family School of Electrical and Computer Engineering, Purdue University, West Lafayette, Indiana 47907, USA}
\email{zgoisman@purdue.edu}

\author[0000-0003-4223-7324]{Massimo Ricotti}
\affiliation{Department of Astronomy, University of Maryland, College Park, 20742, USA}
\email[]{ricotti@umd.edu}

\author[0000-0001-9262-9997]{Christopher N. A. Willmer}
\affiliation{Steward Observatory, University of Arizona,
933 North Cherry Avenue, Tucson, AZ 85751, USA} 
\email[]{cnaw@as.arizona.edu}

\collaboration{all}{Windhorst Cosmology Group}


\begin{abstract} 
The fraction of sources in a field that can be reliably detected at a given flux and signal-to-noise level, known as completeness, is a critical measure for interpreting galaxy number counts and constraining the integrated galaxy light (IGL) used to estimate the Extragalactic Background Light (EBL)\null. We report completeness for the James Webb Space Telescope (JWST) NIRCam imaging sampled from the full SKYSURF-IR archive across 8 NIRCam filters. Artificial sources of known magnitude and size were injected into mosaics and recovered with Source Extractor. We model the 50\% completeness magnitude as a function of exposure time and background surface brightness, finding the background dependence to be consistent across all filters and source sizes, while the exposure-time dependence varies by filter. These models  support other work in the SKYSURF-IR series and are available through a public completeness calculator, following the precedent set by \cite{goisman} for the Hubble Space Telescope (HST).
\end{abstract}




\section{Introduction}\label{sec:intro}

The broad objective of SKYSURF-IR is to use data from the James Webb Space Telescope (JWST) to improve our understanding of the backgrounds detected by its instruments. Of particular interest is the Extragalactic Background Light (EBL), which is the cumulative light from every galaxy across all of time. EBL ranges in wavelength from shortwave ultraviolet to radio and is especially bright in the near infrared ($\lambda\sim1~\mu$m) \citep{driver}. JWST/NIRCam is particularly well suited for detecting this light because a substantial portion of the EBL is brightest in the shortwave near-infrared \citep{SKYSURF1}. Compared to Hubble Space Telescope (HST), JWST has a much larger collecting area and $2\times$ higher angular resolution, so it can detect galaxies to much fainter levels.
In addition, JWST’s sharper PSF reduces source blending, so galaxies that appear merged in HST imaging can be resolved as separate objects. It also concentrates source light more tightly, which improves signal-to-noise for compact sources \citep{Gardner_2023}. 

Previously, project SKYSURF \citep{SKYSURF1, Carleton_2022} utilized HST and its location outside of Earth's atmosphere, along with novel computational techniques, to estimate EBL by measuring its contributing components \citep{SKYSURF3, SKYSURF9, SKYSURF10}. A major factor in estimating EBL is knowing how many light-producing sources are in any given field, or rather how many sources exist in an image whether our instruments successfully detect them or not. This is why completeness estimation is foundational to our purpose. Completeness, for the scope of this paper, is defined as the fraction of sources in a field that can be reliably detected and cataloged as a function of source size and magnitude.

The previous SKYSURF analysis \citep{goisman} estimated the completeness of HST mosaics by injecting artificial galaxies into real mosaics and measuring the fraction that were reliably recovered. Our method is similar to a previous completeness test from \cite{completeness_snigula}, differing mainly in source injection methods, and nearly identical to that of \cite{goisman} with the primary difference being the source of the data (JWST versus HST).

The goal of this study is to produce reliable models that can be turned into a simple tool for calculating completeness as a function of exposure time and background level. These limits can then be used to combine source counts across many fields for robust statistical measurements of galaxy populations. This paper explains the SKYSURF-IR data used in Section \ref{sec:data}, with methods for determining completeness of the data in Section \ref{sec:methods}. The methods include our technique for separating mosaics into individual exposure-time `buckets' in Section \ref{sec:exptime_bucketing}, our process of injecting artificial sources into an image with GalSim \citep{galsim} in Section \ref{sec:injection}, as well as the SExtractor \citep{sextractor} configuration parameters in Section \ref{sec:extraction}. We present visualizations of resulting fits from  this simulation in Section \ref{sec:results}, modeling completeness as a function of exposure time, magnitude, and size for 8 NIRCam filters. Finally, we discuss the results in Section \ref{sec:discussion}. All magnitudes in this paper use the AB system \citep{ABmag}.


\section{Data} \label{sec:data}
This analysis uses archival JWST NIRCam images from cycles 1 and 2, downloaded by the SKYSURF-IR team from the Mikulski Archive for Space Telescopes (MAST)\null. The data comprise all publicly available NIRCam imaging at the time of download. Further details of the SKYSURF-IR data will be presented by \cite{ralph_paper} and \cite{jessica_paper} (in prep.). The JWST data used in this paper can be found in MAST\null.\footnote{\dataset[doi:10.17909/2qtd-8748]{https://doi.org/10.17909/2qtd-8748}} We used the Level 1 and 2 products within the observations listed under this DOI.

Data reduction was performed on the raw uncalibrated (\texttt{\_uncal}) exposures using version 1.20.2 of the JWST Science Calibration Pipeline \citep{Bushouse2022} with CRDS context \texttt{jwst\_1464.pmap}. Stage 1 (\texttt{Detector1Pipeline}) converted the uncalibrated files to count-rate images (\texttt{\_rate}), and Stage 2 (\texttt{Image2Pipeline}) applied flat-field corrections and flux calibration to produce calibrated exposures (\texttt{\_cal}). The calibrated frames were then processed through JUMPROPE \citep{DSilva2025}, which applied 1/$f$ noise correction, sky subtraction via the \textsc{ProFound} package \citep{Robotham2018}, wisp removal, and sky background renormalization. Stage 3 (\texttt{calwebb\_image3}) drizzled the processed frames into final mosaic images (\texttt{\_i2d}) at a pixel scale of 0\farcs030~pixel$^{-1}$. Because this process subtracts the sky, the background values in this analysis are the pre-subtraction measurements from \cite{ralph_paper} (in prep.), which are used in our final model. These backgrounds were measured on the individual exposures before sky subtraction by dividing each exposure into $64\times64$~pixel regions, keeping only the regions free of objects, and taking the median sky surface brightness in each one. The reported background is the median of all those object-free regions.


Not all available mosaics are suitable for testing. It would not serve this exercise well if we used images where completeness is not useful or with large bright objects for our injected sources to land on top of. We excluded images with a source density above $5\times10^{-4}$ detections per pixel. We also excluded images with major artifacts or obstructions such as large diffraction spikes, nearby galaxies, wisps, dragon's breath, or unusual noise. Finally, we required pointings be at least 25$^{\circ}$ from the Galactic plane to minimize contamination from Galactic light such as stars.

For 8 NIRCam filters (F090W, F115W, F150W, F200W, F277W, F356W, F410M, F444W), we selected about 10 mosaics each with effective exposure times log-spaced from $10^2$ to $10^4$~seconds. At each target exposure time, we took the first mosaic in the archive list that passed the cuts described above.  Because mosaics are constructed from dithered exposures, the exposure times vary across each image. We account for this by splitting each mosaic into exposure-time buckets (Section \ref{sec:exptime_bucketing}). This gives us both the effective exposure-time range across mosaics and the dithered exposure-time range within each mosaic.
The mosaics used in this work are listed in Table \ref{tab:fields}.

\begin{figure}[h]
    \centering
    \includegraphics[width=\columnwidth]{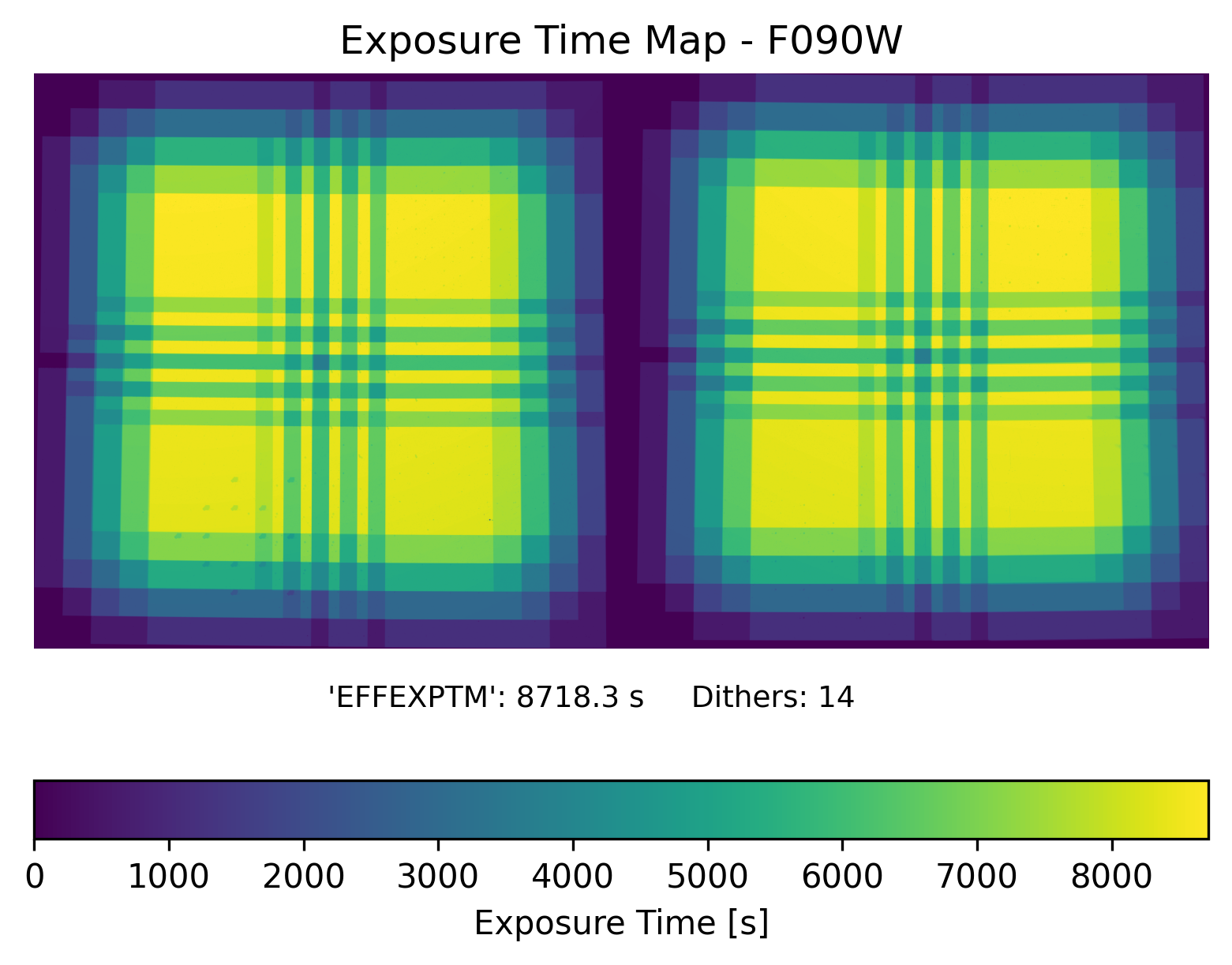}
    \caption{Exposure-time map for an F090W mosaic, derived from the weight map as described in Section \ref{sec:exptime_bucketing}. The dither pattern is visible as a grid of overlapping regions, with the brightest (yellow) areas receiving the full dither exposure, the darker areas showing regions with fewer overlapping drizzled exposures, and the darkest (purple) edges receiving only a single exposure. This particular mosaic has 17 dither positions, which our bucketing groups into 14 exposure-time buckets, an unusually high number compared to the typical 3--5 dithers seen in most of our sample.}
    \label{fig:expmap}
\end{figure}
\begin{figure}[h]
    \centering
    \includegraphics[width=\columnwidth]{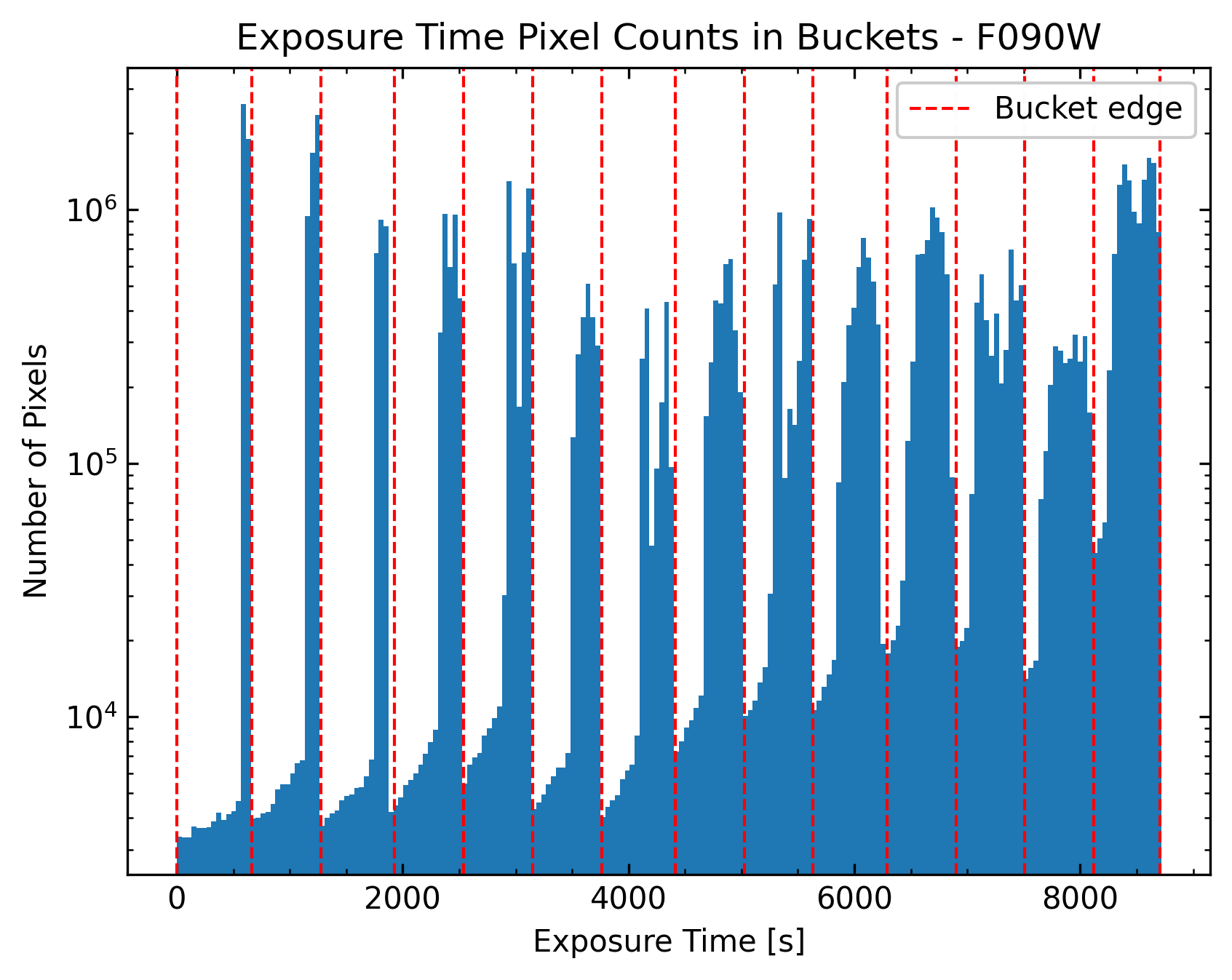}
    \caption{Histogram of pixel counts per exposure time for the F090W mosaic shown in Figure~\ref{fig:expmap}. Counts are shown on a log scale. The distinct peaks and the steps leading up to them are created by dithering, with the steps slightly smoothed by the drizzling algorithm used to build the mosaic. The red dashed lines mark the boundaries of buckets described in Section~\ref{sec:exptime_bucketing}.}
    \label{fig:exphist}
\end{figure}
\section{Methods} \label{sec:methods}


\begin{figure*}[t]
    \centering
    \includegraphics[width=\textwidth]{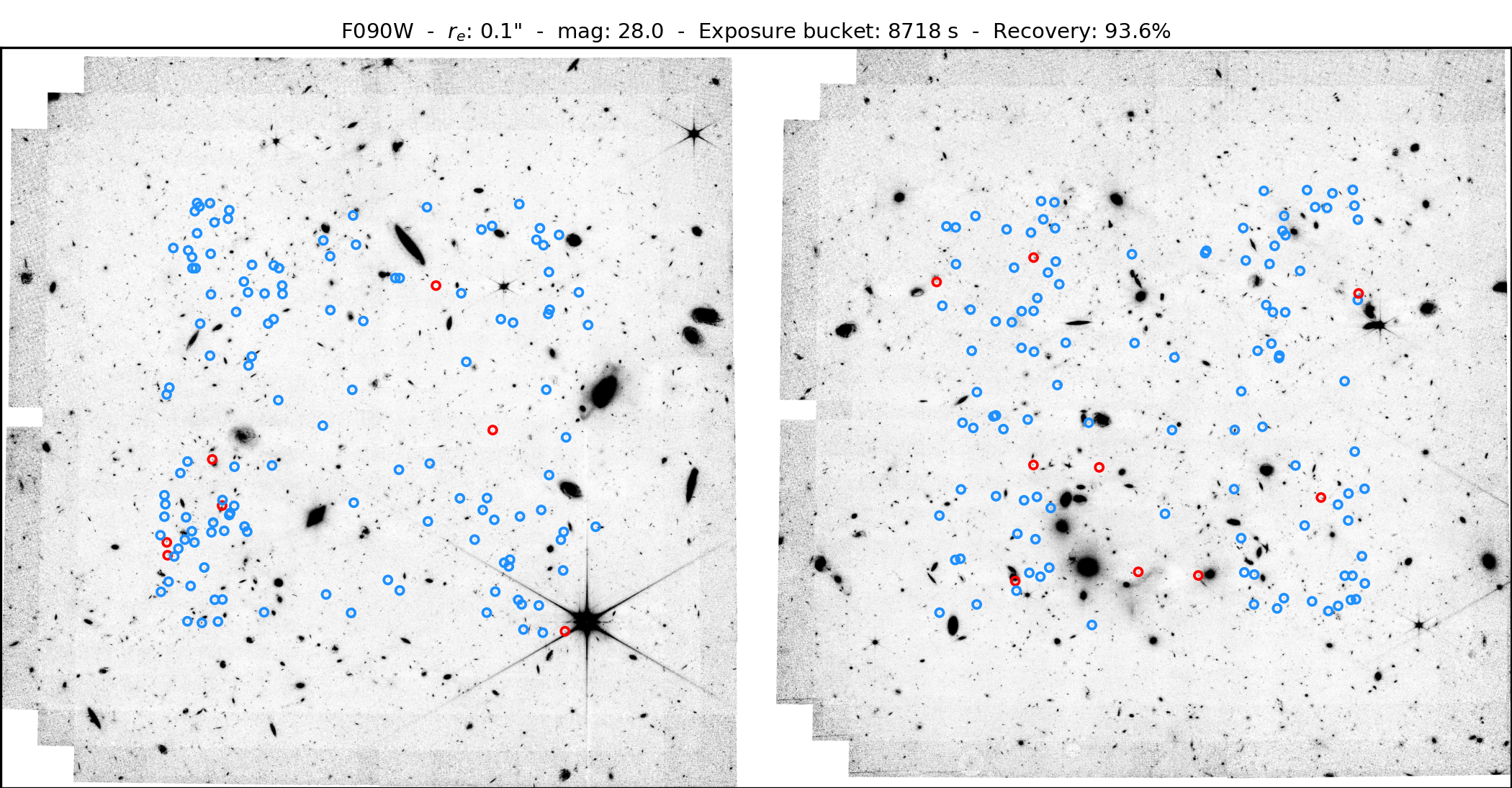}
    \caption{Recovery visualization example for the same mosaic used in Figures \ref{fig:expmap} and \ref{fig:exphist} at mag=28.0 and $r_e$=0\farcs1. This particular instance is source injection into the maximum exposure-time bucket. The sources fall into 8 distinct regions, which match the 4 short wavelength detectors in each of NIRCam’s two modules, with module A on the left and module B on the right. Blue circles indicate recovered sources and red circles indicate unrecovered sources.}
    \label{fig:recovery_vis}
\end{figure*}

\subsection{Exposure-Time Bucketing} \label{sec:exptime_bucketing}

All of the mosaics in our sample are constructed from multiple exposures, overlaid in a dither pattern, where pixels are combined through drizzling \citep{Fruchter_2002, Fruchter_2010} to create higher resolution and deeper images. This is especially prevalent in the F090W--F200W bands because their detectors have smaller pixels. Because exposure time varies across each mosaic due to this dithering technique, it would be inaccurate to examine completeness of an entire image without understanding the variation of depth at each location. Figure \ref{fig:expmap} shows a typical exposure-time map  derived from the \texttt{WHT} image generated by the pipeline (FITS extension 4 of the i2d image) by normalizing the weight values so that the maximum value is 1 and then scaling by the effective exposure time (keyword \texttt{EFFEXPTM} in the FITS extension 1 header). \texttt{EFFEXPTM} is the exposure time excluding detector resets, slightly shorter than the exposure time reported by APT and the ETC\null.

We  identified distinct exposure-time buckets within each map using the SciPy function \texttt{find\_peaks} \citep{scipy} on the exposure-time histogram (an example of which shown in Figure \ref{fig:exphist}) and using the relative bin peaks and valleys to distinguish between the different exposure times. Although this method is not perfect, it is capable of obtaining the exposure-time buckets to within 20~seconds of the true exposure boundaries. We define the effective exposure time of each bucket as the maximum exposure time within it, just as  \texttt{EFFEXPTM} is defined for a full mosaic. 

Each bucket was treated as a separate image for the purpose of source injection and recovery. The number of injected sources $n$ was between 50 and 250 depending on the number of valid pixels available in each bucket:
\begin{equation}\label{eqn}
n = \max \left( 50, \min \left( 250, \left[ 250 \cdot \frac{N_{\text{valid}}}{N_{\text{max}}} \right] \right) \right)\quad,
\end{equation}
where $N_{\text{valid}}$ is the number of valid pixels in a given bucket, and $N_{\text{max}}$ is the maximum valid pixel count across all buckets in the mosaic, corresponding to the bucket at the mosaic's overall effective exposure time.

The number of buckets varies by wavelength. The F090W--F200W bands typically require  3--16 buckets per mosaic giving roughly 50 buckets per band in the whole sample. The F277W--F444W bands have dithers offset by only a few pixels, so the bucketing technique produces fewer buckets, roughly 20 per filter altogether.

\subsection{Source Injection} \label{sec:injection}
We created artificial sources to simulate galaxies using the GalSim Python package \citep{galsim}. The sources range in size from 0\farcs01 to 1\farcs0 in effective radius ($r_e$) and in magnitude from 20  to 32, the range for which completeness is relevant. The $r_e$ grid consists of 9 values, logarithmically spaced between 0.01 and 1.0, and the magnitude grid has quarter-magnitude increments from 20 to 32. The faint end of the magnitude grid extends beyond the point at which we expect to detect sources but gives the curve fits (Section \ref{sec:recovery}) a stable floor.

All sources were generated as a S\'{e}rsic profile of index 1 (an exponential disk) and inclination of 0\degr. These parameters  represent a simple and well-understood light distribution. While they do not represent the diversity of galaxies in nature, fixing these parameters isolates magnitude and $r_e$ as the only variables in a complex process. We then convolved each source with a Gaussian point spread function (PSF) appropriate for each NIRCam filter at a pixel scale of 0\farcs03/pixel. The PSF widths were derived from observational data and are specifically relevant to the fields in which our mosaics reside \citep{pearls}. A zeropoint of 28.0865 AB mag was applied to convert source magnitudes to flux density \citep{pearls}.

One magnitude and size combination at a time, sources were injected at random positions in each mosaic with the number per mosaic set as described in Section \ref{sec:exptime_bucketing}. This process was repeated for every combination of size and magnitude in the grid.


\subsection{Source Extraction} \label{sec:extraction}
To check for object detection, we used the program Source Extractor (SExtractor) \citep{sextractor}. Most of the parameters in our SExtractor configuration were found through extensive experimentation by \cite{pearls} and \cite{goisman} with the key parameters being a minimum detection area of 5.0~pixels, a detection threshold of 1, an analysis threshold of 1, and a $5\times5$ Gaussian convolution filter with $\sigma = 3$~pixels. The number of deblending sub-thresholds was 32, and the minimum contrast parameter for deblending was 0.06. SExtractor estimated and subtracted any residual background using a $256\times256$~pixel mesh smoothed with a $9\times9$ filter and measured photometry relative to a local background annulus 100~pixels thick, following the CANDELS cold-mode settings \citep{Galametz_2013}.  SExtractor used the pipeline-generated weight image for weighting. Our code then compared the SExtractor catalog with our injection coordinates, and a source was considered a match if SExtractor detected it within 6~pixels of its injection location. Figure \ref{fig:recovery_vis} shows an example of recovered and unrecovered sources. 

While there certainly could be more conservative matching criteria, the 6-pixel radius serves adequately in this analysis. However, because it accepts any detection within 6~pixels, the completeness we present should be considered an upper limit, and a stricter matching requirement would make our completeness magnitudes brighter. The exception is the largest sources, where a match radius scaled to source size would recover more real detections and make the completeness magnitudes fainter. Appendix \ref{app:validation} describes tests of  matching requirements.

\section{Results} \label{sec:results}
Our final model gives the 50\% completeness magnitude as a function of exposure time, background, source size, and filter. Section \ref{sec:recovery} describes the recovery rates for each exposure-time bucket, and Section \ref{sec:completeness_curves} uses those rates to build completeness curves as a function of source size. Section \ref{sec:exptime} fits the 50\% completeness magnitude against exposure time with a correction for background, and Section \ref{sec:SED} compares the results across filters.


\subsection{Recovery Rates} \label{sec:recovery}
\begin{figure*}[htbp]
    \centering
    \includegraphics[width=\textwidth]{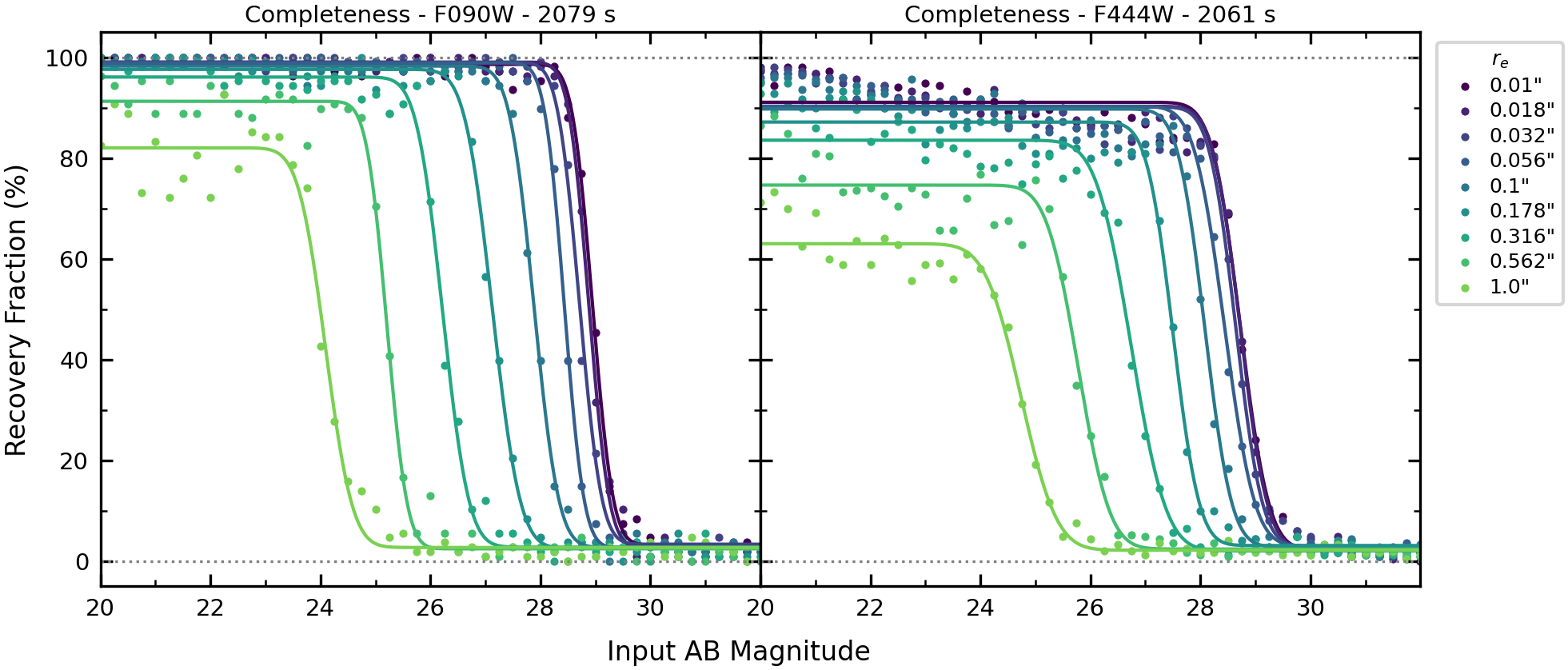}
    \caption{Completeness curves for F090W (left) and F444W (right) at similar exposure times. Points show the recovery fraction as a function of input magnitude for 9 effective radii ranging from 0\farcs01 to 1\farcs0, as shown in the legend. Solid curves show Equation~\ref{eq:frac} fits to the points for each radius. The F444W mosaic plotted targets the galaxy cluster MACS J1149.6+2223, so its lower plateaus may reflect the more crowded field as well as the wider PSF.}
    \label{fig:completeness_curves}
\end{figure*}

For each mosaic, the recovered sources (Section \ref{sec:exptime_bucketing}) produce recovery fractions as a function of magnitude and source size. 
As shown in Figure~\ref{fig:completeness_curves}, each recovery curve has a bright-end plateau, a transition region where recovery drops sharply, and a faint-end floor near 0\%. At bright magnitudes, compact sources are recovered close to 100\% of the time, while extended sources plateau lower, below 50\% in 73 of the 3177 injection scenarios. Almost all of these are at $r_e \ge 0\farcs562$ across all filters. The plateau decreases with size mainly due to blending \citep{SKYSURF3}. An extended source covers more area, so it is more likely to overlap with a nearby object. Visual inspection of the unrecovered bright sources shows that they blend with nearby objects, such as larger galaxies or diffraction spikes. In some filters, the recovery fraction also rises slightly toward the bright end because a fainter source is more likely to be confused with a neighbor, and the flat plateau of Equation~\ref{eq:frac} averages over this slope.
Surface brightness, instead, sets where each curve drops, because every source becomes undetectable when surface brightness falls below the detection threshold, and a more extended source reaches that point at a brighter magnitude because its light is spread out over more pixels.


\subsection{Completeness Curves} \label{sec:completeness_curves}
\begin{figure}[htbp]
    \centering
    \includegraphics[width=1.06\columnwidth]{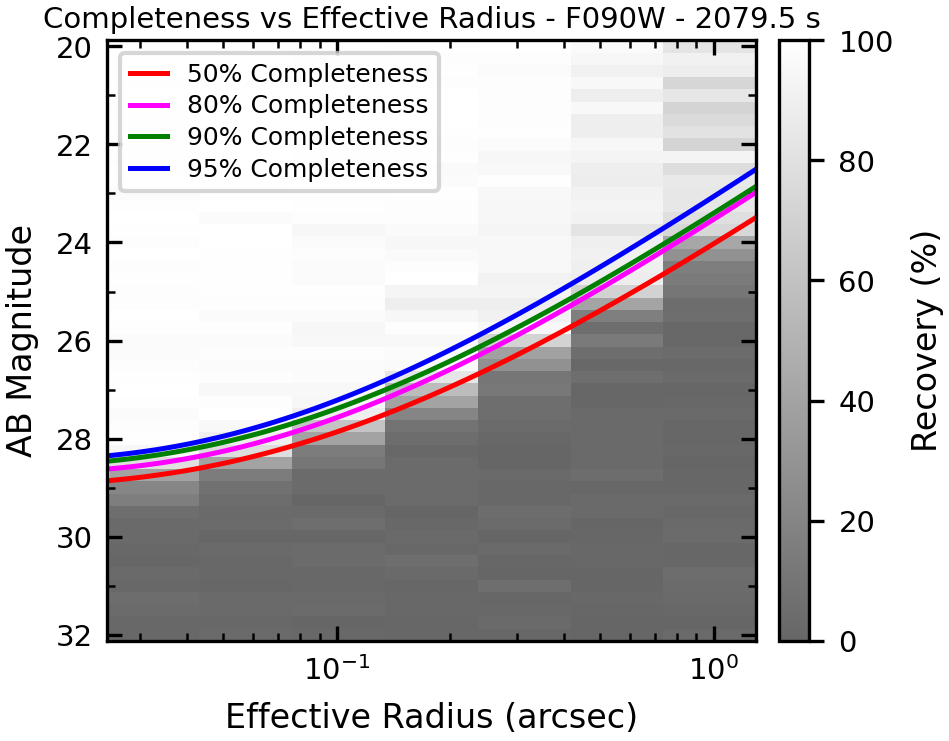}
    \caption{Completeness as a function of effective radius. The four curves show the completeness limits for 50\% (red), 80\% (magenta), 90\% (green), and 95\% (blue). The boxes represent the fraction of object recoveries for that magnitude/size bin with darker boxes representing smaller recovery fractions as shown by the color bar at the right.}
    \label{fig:boxplot}
\end{figure}

For any filter and source size, the recovery fraction is well fit by
\begin{equation}
R(m) =  \frac{A}{2}\ \mathrm{erfc}\left[k\left(m - m_c\right) \right] + R_0 \quad,
\label{eq:frac}
\end{equation}
where erfc is the complementary error function, $R$ is the recovery fraction (\%) at injected magnitude $m$, $A$ is the height of the bright-end plateau above the floor (\%), $m_c$ is the magnitude at the center of the transition, $k$ sets how sharply recovery drops, and $R_0$ is the faint-end floor (\%).
Solving Equation~\ref{eq:frac} gives magnitude $m_X$ at which the survey is $X\%$ complete for any $X$\null. 
Fitting these values with the function from \cite{goisman}, 
\begin{equation}\label{eq1}
m_X = v + w \frac{\log_{10} \left(r_e\right) - x_0 - 1}
{1 + e^{-z \left(\log_{10} \left(r_e\right) - x_0\right)}}\quad ,
\end{equation}
gives the dependence on source size.  Here 
the parameters $v$ (mag), $w$ (mag dex$^{-1}$), $x_0$ ($\log_{10}$ arcsec), and $z$ (dex$^{-1}$) are derived from the recovery data. The second term approaches zero as $r_e$ approaches zero, and $v$ is the point-source completeness limit. The parameter $w$ is the slope at which $m_X$ brightens with increasing source size, $x_0$ is the size scale at which the completeness magnitude begins to drop off, and $z$ affects the concavity of the curve. The combination of these parameters provides the completeness magnitude for a source of a specific radius, on a per-filter and per-exposure-time basis. Figure \ref{fig:boxplot} shows the effect of source size on
the recovery rate for an example filter and exposure time.

For any given source size and exposure-time bin, the 90\% and 95\% completeness magnitudes can only be defined if the Equation~\ref{eq:frac} fit actually crosses those thresholds. When the bright-end plateau falls below 90\%, as described in Section \ref{sec:recovery}, no such crossing exists for that bin, leaving the corresponding point undefined. Because this occurs frequently across our size and exposure-time grid, the 95\% and 90\% curves in Figure \ref{fig:boxplot} are often poorly constrained or missing entirely. Nevertheless, the 50\% and 80\% curves, which almost always have a valid definition, remain well-behaved. The 50\% curve is the least sensitive to blending and falls where the Equation~\ref{eq:frac} recovery curves are steepest, so we use the 50\% completeness magnitude, $m_{50}$, for the rest of this paper. These completeness curves are also used by \cite{jessica_paper} (in prep.). Figure \ref{fig:boxplot} shows an example where all of the curves are well defined.


\begin{figure}[htbp]
    \centering    \includegraphics[width=\columnwidth]{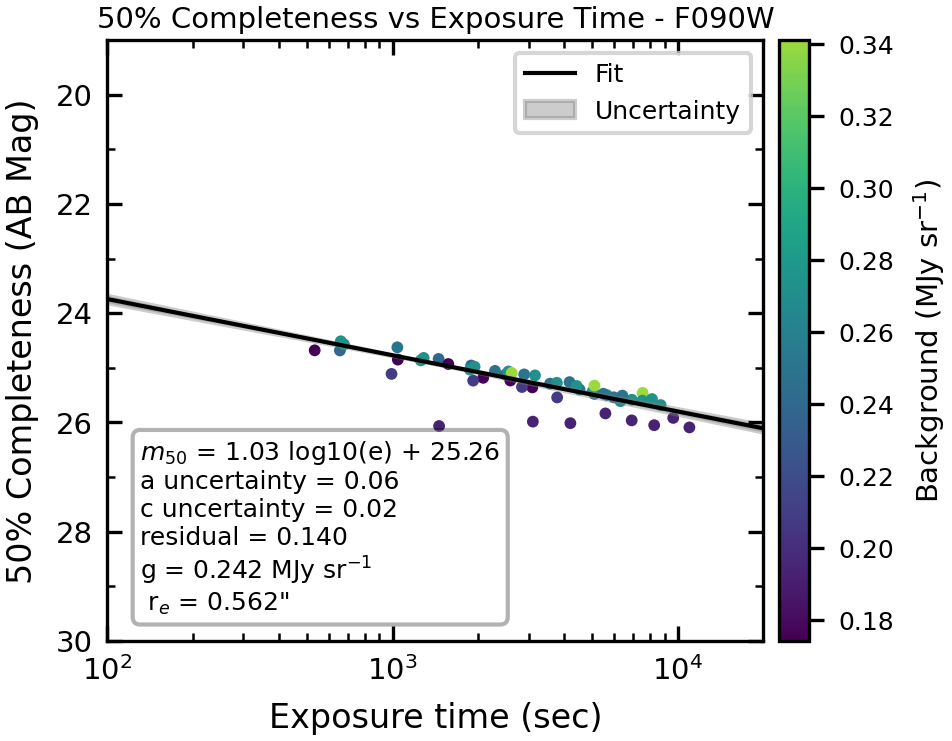}
    \caption{Observed 50\% completeness magnitude as a function of exposure time for F090W  at 0\farcs562.   The line shows  a regression with outliers rejected, and the shaded area is the uncertainty range. Point colors represent background surface brightness (MJy/sr) as shown in the color bar at the right. 
    }
    \label{fig:completeness_exptime}
\end{figure}
\begin{figure}[htbp]
    \centering    \includegraphics[width=\columnwidth]{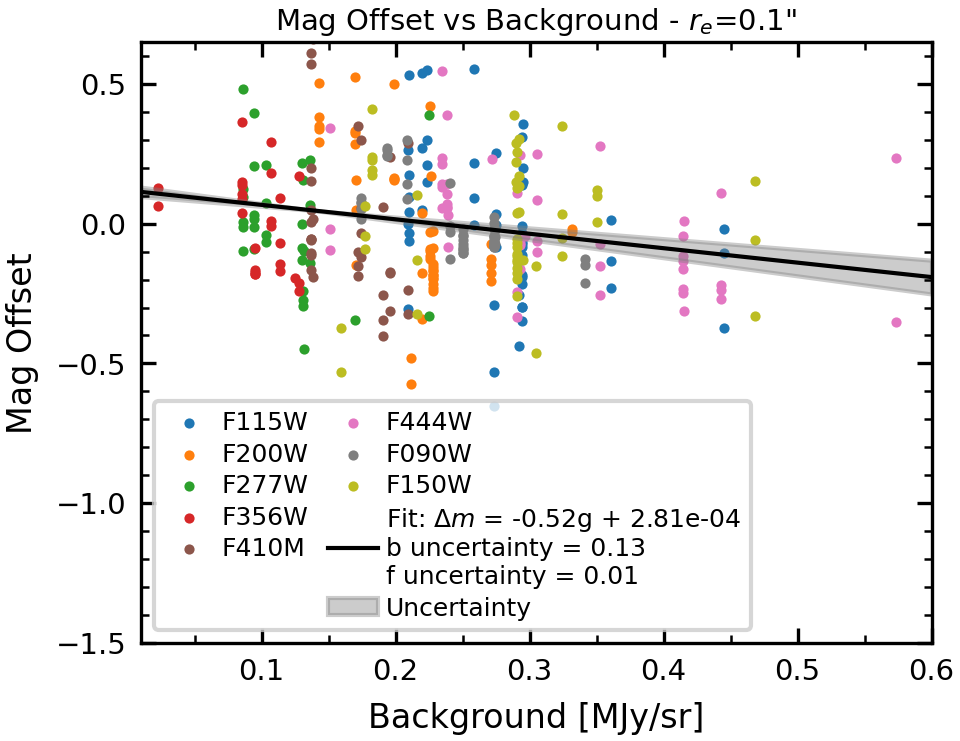}
    \caption{Background correction $\Delta m$ (offset of each bucket's 50\% completeness magnitude from the exposure-time fit) plotted against background surface brightness for $r_e=0\farcs1$. Filters are indicated by color, and the black line is the fit to Equation \ref{eq3}, with the shaded region showing the uncertainty range of the fit. 
    The standard deviation of $\Delta m$ is 0.22~mag.}
    \label{fig:residual}
\end{figure}
\subsection{Completeness as a Function of Exposure Time}\label{sec:exptime}
For each filter and each of the 9 injected effective radii, the 50\% completeness magnitude is consistent with a linear regression in (log) exposure time as described by \cite{goisman} 
\begin{equation}\label{eq2}
m_{50} = a\left[\log_{10}(e) - \langle \log_{10}(e) \rangle\right] + c \quad ,
\end{equation}
where $m_{50}$ is the 50\% completeness magnitude, $e$ is the exposure time in seconds, $a$ is the best-fit slope (mag dex$^{-1}$), $c$ is the best-fit intercept (mag), and $\langle \log_{10}(e) \rangle$ is the average of $\log_{10}(e)$ for that filter (dex). Outliers were rejected from the fit using Tukey fencing \citep{tukey1977}, which flags residuals more than 1.5 times the interquartile range below the first quartile or above the third quartile. Figure \ref{fig:completeness_exptime} shows one example of this fit.\footnote{The full set of completeness curves, completeness versus effective radius plots, exposure-time plots, and background correction plots for all 8 filters and all effective radii is available at \url{https://doi.org/10.5281/zenodo.24145936}.}
Most points fall close to the fit, though there is considerable scatter at short exposure times for the most extended sources (1\farcs0), an effect discussed in Sections \ref{sec:recovery} and \ref{sec:completeness_curves} in which the sources are blending with objects and noise. This pattern holds true across the full set of exposure-time plots: as effective radius increases, the data points become increasingly  scattered at short exposure times, then converge toward the regression line as exposure time increases. Longer exposures also raise the plateau for extended sources, which narrows the spread across sizes. Compact sources show a slight decline in plateau with exposure time because deeper exposures reveal more faint background sources and increase blending. The fit in Figure \ref{fig:completeness_exptime} matches what we expect, with the 50\% completeness magnitude getting fainter as exposure time increases. The same relationship holds across all effective radii, and the main difference between sizes is the intercept $c$, which is brighter for more extended sources.

An additional result, similar to previous completeness exploration \citep{goisman}, shows that background surface brightness has only a small effect on the completeness magnitude. To measure this effect, we fit the offset of each bucket's 50\% completeness magnitude against background surface brightness (Figure \ref{fig:residual}). This  ``background correction'' is given by:
\begin{equation}\label{eq3}
\Delta m = b\left(g - \langle g \rangle\right) + f \quad ,
\end{equation}
where $\Delta m$ is the offset from the Equation~\ref{eq2} exposure-time fit (mag), $g$ is the background surface brightness in $\text{MJy}\ \text{sr}^{-1}$, $b$ is the fit slope ($\text{mag per}\ \text{MJy}\ \text{sr}^{-1}$), $f$ is the intercept (mag), and $\langle g \rangle$ is the average background surface brightness for that filter. The background correction stays close to zero across the available range with only a slight negative trend. Background brightness therefore has little effect on the completeness magnitude once exposure time is accounted for, though we still include it in our final model. The fields in our sample lie outside the Galactic plane and were chosen to be distant from any major sources of light contamination, and therefore the background correction derived here may not apply in high-background fields.

The exposure-time and background models can be combined into a single completeness model  \citep[following][]{goisman}:
\begin{equation}\label{eq4}
m_{50} = a\left[\log_{10}(e) - \langle \log_{10}(e) \rangle\right] + b\left[g - \langle g \rangle\right] + c \quad ,
\end{equation}
where 
all variables have the meanings defined above.
$a$ and $c$ are fit independently for each filter and $r_e$, and $b$ is fit once per $r_e$ but pooled across all 8 filters. These constants are given in Table \ref{tab:coeff}.

The difference between the observed 50\% completeness magnitudes in different fields and those predicted by Equation \ref{eq4} has a standard deviation close to a quarter of a magnitude for all source sizes and slightly higher for the largest sources (1\farcs0). The cause of this scatter is not yet known. It is presumably due mainly to differences in source density between fields (``cosmic variance''), but a test requires further work.

\begin{figure*}[htpb]
    \centering
    \includegraphics[width=\textwidth]{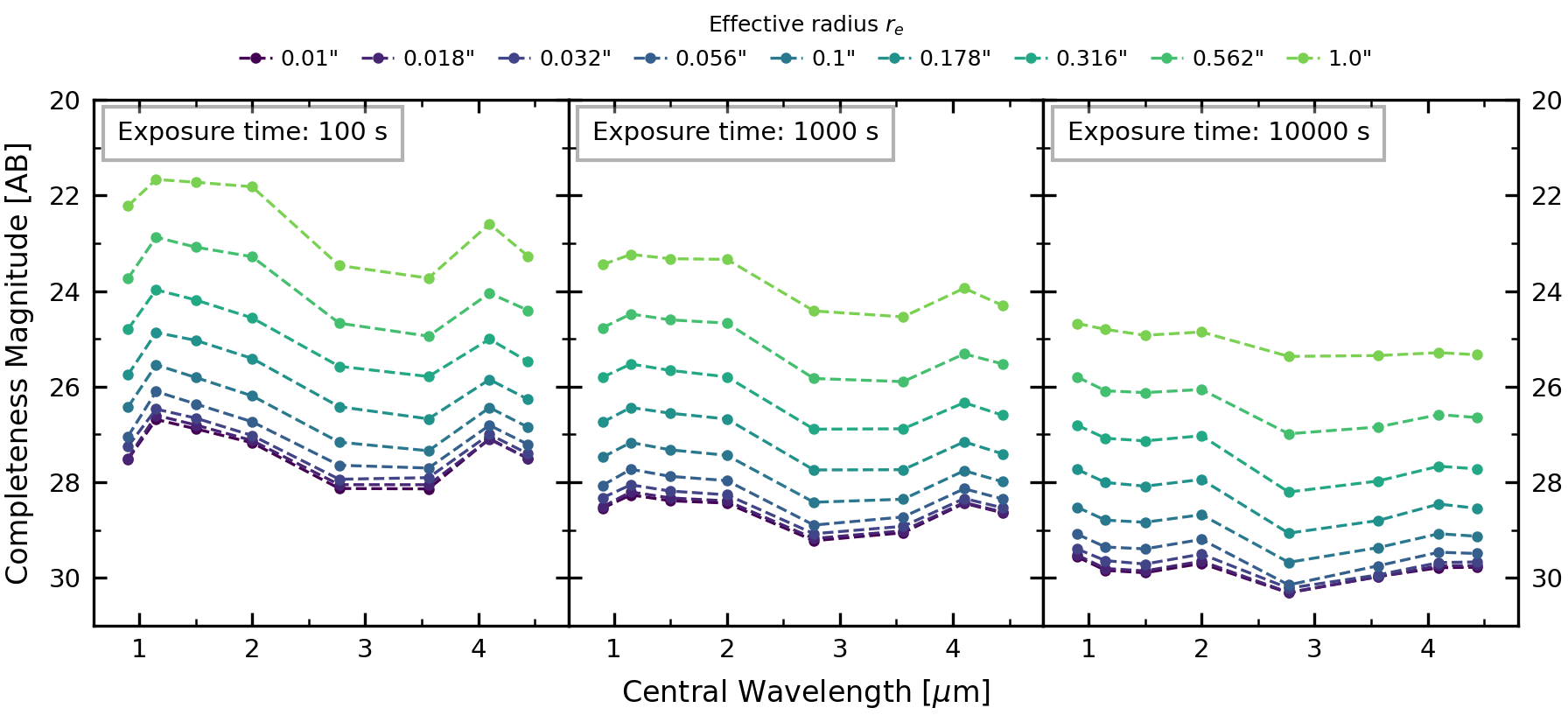}
    \caption{50\% completeness magnitude as a function of central wavelength, for effective radii ($r_e$) ranging from 0\farcs01--1\farcs0, spaced logarithmically, at exposure times of $10^2$ (left), $10^3$ (middle), and $10^4$ (right) seconds. The wavelength-dependent structure, a minimum near F277W/F356W and a decline at F090W relative to its neighbors, straightens out as exposure time increases.}
    \label{fig:sed}
\end{figure*}

\subsection{Completeness SED}\label{sec:SED}
The depth of a NIRCam image depends on background light, largely controlled by the filter and solar elongation angle, on instrumental noise, and on exposure time. Figure~\ref{fig:sed} shows how these interact.
Completeness reaches the faintest magnitudes near F277W and F356W and is shallower at both shorter and longer wavelengths. This behavior traces to the zodiacal light spectrum, the dominant source of sky background from roughly 1--4~$\mu$m \citep{O’Brien_2023}. Zodiacal light has two main components, sunlight reflected off interplanetary dust at shorter wavelengths and thermal emission from that same dust at longer wavelengths \citep{SKYSURF11}, which cross near 3~$\mu$m, creating a minimum in sky brightness \citep{rigby2023}. This minimum is visible in the observed sky-SB measurements of \citet{pearls}. F277W and F356W sit in this valley, see the darkest sky, and reach the deepest completeness as a result. This is confirmed by our own measured backgrounds (Table \ref{tab:background}), where F277W and F356W show significantly lower background than the other six filters, several standard deviations below the shortwave group, while F444W shows both the highest background and greatest spread across fields.

At exposure times $10^2$ and $10^3$~seconds, F090W reaches a slightly deeper completeness limit than the other shortwave filters. However, this advantage disappears by $10^4$~seconds. This is likely not a background effect. Our measured backgrounds for F090W--F200W overlap within their spreads, so F090W's sky is not distinctly different from the other shortwave filters. F410M is a medium-band filter and transmits less light than the wide filters, which is why its completeness magnitude is brighter than its neighbors'.

\begin{deluxetable}{cccc}
\tablecaption{Measured Background Surface Brightnesses \label{tab:background}}
\tablehead{
\colhead{Filter} & \colhead{Mean} & \colhead{Median} & \colhead{Std.\ Dev.} \\
\colhead{} & \colhead{(MJy/sr)} & \colhead{(MJy/sr)} & \colhead{(MJy/sr)}
}
\startdata
F090W & 0.246 & 0.250 & 0.043 \\
F115W & 0.277 & 0.275 & 0.058 \\
F150W & 0.280 & 0.291 & 0.072 \\
F200W & 0.215 & 0.226 & 0.043 \\
F277W & 0.118 & 0.103 & 0.034 \\
F356W & 0.095 & 0.095 & 0.028 \\
F410M & 0.166 & 0.172 & 0.027 \\
F444W & 0.320 & 0.293 & 0.098 \\
\enddata
\tablecomments{Table values show the statistics for the 10 fields sampled. The shortwave filters (F090W--F200W) are similar within their spread. F277W, F356W, and F410M are near the zodiacal minimum discussed in Section \ref{sec:SED}.}
\end{deluxetable}

\section{Discussion}\label{sec:discussion}
Across all filters and effective radii (Table \ref{tab:coeff}), the background coefficient $b$ (in mag per $\text{MJy}\ \text{sr}^{-1}$) is remarkably consistent, ranging only from $-0.53$ to $-0.46$ with a standard deviation of 0.018 around a mean of $-0.51$. This suggests that background surface brightness has a similar effect on completeness magnitude, regardless of filter or source size. 

\begin{figure}[htbp]
    \centering
    \includegraphics[width=\columnwidth]{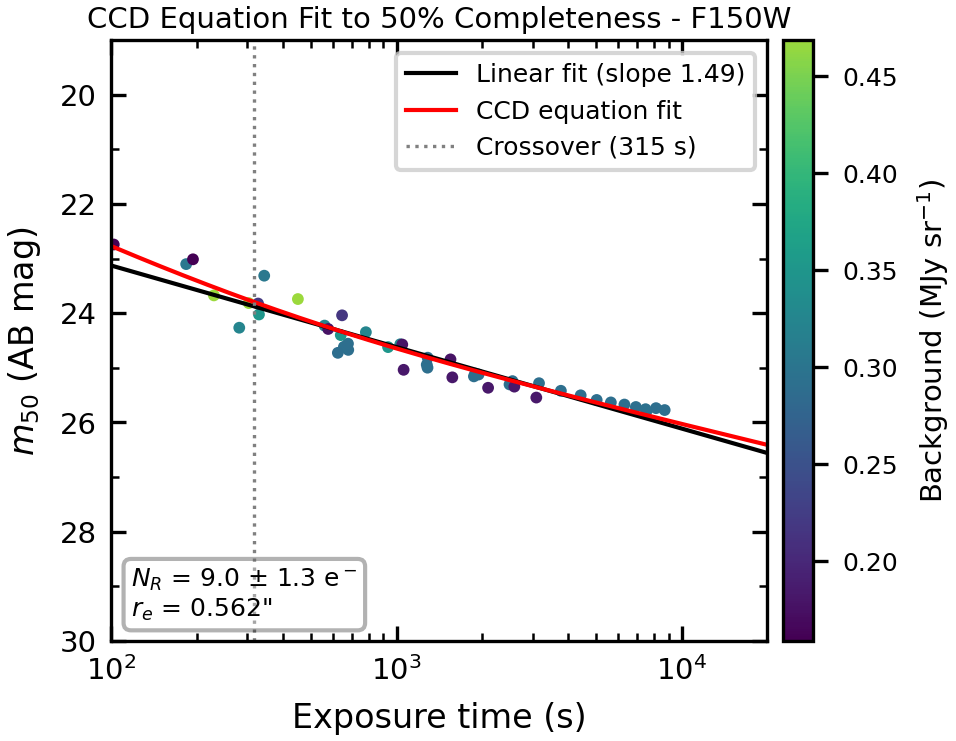}
    \caption{50\% completeness magnitude as a function of exposure time for F150W at $r_e = 0\farcs562$, with the linear fit (black) and the CCD equation fit (red, Equation \ref{eq:ccd}). The dotted line marks the crossover time where sky noise and read noise are equal. Point colors represent background surface brightness.}
    \label{fig:ccd}
\end{figure}

The exposure-time coefficient $a$ (in mag per dex) 
varies by filter and source size. The variations by filter follow a pattern: the slope is lowest for F090W and F356W, and highest for F115W and F150W\null.
%
The exposure-time slopes (Table~\ref{tab:coeff}) in F115W and F150W are steeper than expected for sky-limited images. A likely explanation is detector read noise, given by
\citep[][and neglecting the insignificant dark current]{Howell2006}:
\begin{equation}\label{eq:ccd}
m_{50} = -2.5\log_{10}\left(\frac{\sqrt{N_S\,t + N_R^2}}{t}\right) + C \quad ,
\end{equation}
where $t$ is the exposure time in seconds, $N_S$ is the sky count rate in e$^-$ s$^{-1}$ pixel$^{-1}$, $N_R$ is the effective read noise in e$^-$ pixel$^{-1}$, and $C$ is a constant (mag). We converted each background to $N_S$ using the \texttt{PHOTMJSR} calibration keyword. Our mosaics combine several exposures, so $N_R$ represents an effective read noise for the
full stack. Figure \ref{fig:ccd} shows an example fit, 
for which  $N_R = 9.0 \pm 1.3$ e$^-$, and sky noise and read noise are equal at $t = N_R^2/N_S \approx 315$~s. Below that time, read noise dominates, and the slope approaches 2.5~mag per dex. Above it, the slope approaches the sky-limited 1.25, 
and a single linear fit across the full range comes out steeper than 1.25.

The exposure-time slopes in F090W and F356W are distinctly smaller than 1.25, i.e., exposure time doesn't add sensitivity as fast as expected in these filters. The most likely explanation is that confusion noise is significant.
The four remaining filters have exposure time slopes not far from 1.25.  Read noise cannot be measured in F090W, F356W, and F410M because these filters have few or no exposures shorter than 500~s (Table~\ref{tab:fields}) and in F444W apparently because of its high background. Read noise may be less important in F277W because the larger pixels of the NIRCam long-wave detectors collect more background per pixel. We do not have an obvious explanation for F200W, which has short exposures similar to those in F115W\null. Perhaps the effects of read noise and confusion offset each other.
The combination of noise sources in evidence is a reminder that the results presented here are valid only for exposure times within the range studied for each filter.

Completeness is not straightforward to compare between JWST and HST because the JWST archive is still small compared to HST's, and JWST's pointings include both extragalactic ``blank'' fields and galaxy-cluster fields. The longest exposures mostly target blank fields, which contain relatively few bright nearby sources, while cluster fields and their parallels are  more crowded. Within our sample, crowded fields lower the measured completeness because the probability of source blending increases as more objects come into view. The effect is strongest on the bright-end plateau, where it pulls recovery below the 90\% and 95\% completeness levels. Removing the cluster fields, or comparing the same fields observed by HST and JWST, would show how much field type affects completeness, and we leave this for future work.

Although we limited the object density of the images used in this analysis (Section \ref{sec:data}), we did not filter so strictly as to select only the most ideal, sparse images, as doing so would bias our results and reduce their usefulness. Our goal is to characterize the completeness of our archival sample as it exists, not of the Universe as a whole, because we intend to use these results to understand the sky background within the existing dataset.

We have also built a public completeness calculator, the NIRCam Imaging Completeness Estimator (NICE), following \cite{goisman}. NICE runs as either a graphical interface or a command-line tool and is available on the SKYSURF-IR website\footnote{\url{https://sites.google.com/asu.edu/skysurfir/home}} and GitHub.\footnote{\url{https://doi.org/10.5281/zenodo.23671490}} Using the coefficients in Table \ref{tab:coeff} with Equation \ref{eq4}, users can estimate the 50\% completeness magnitude for a given filter, exposure time, background, and source size or the approximate completeness percentage for a given magnitude without the need to run our full pipeline.

\section{Summary}\label{sec:summary}
This paper has reported JWST NIRCam completeness limits across 8 filters using data drawn from the SKYSURF-IR archive. The 50\% completeness magnitude is the most reliable because the 90\% and 95\% levels are undefined for some filters and exposure times due to confusion.
The 50\% completeness  magnitude depends on source size, exposure time, and background surface brightness (Equation \ref{eq4}). The background coefficient is consistent across all filters and radii, while the exposure-time coefficient varies by filter. 
Measured completeness magnitudes for individual fields differ from the calculated values by $\la$0.25~mag~rms.

The reported completeness limits are valid only for exposure times sampled by the data, $\sim$200--12,000~s but a narrower range for some filters (Table~\ref{tab:fields}), and for fields with low to moderate sky backgrounds and source densities.
The results are also affected by the tendency of JWST observations to target crowded, scientifically interesting fields, although the 50\% completeness magnitude is less sensitive to this effect than the 90\% and 95\% levels.

These results support other work in the SKYSURF-IR series, and all of the code used is publicly available on the SKYSURF-IR website and GitHub along with a GUI/CLI completeness calculator.

\begin{acknowledgments}
This work is based on observations made with the NASA/ESA/CSA James Webb Space Telescope. The data were obtained from the Mikulski Archive for Space Telescopes at the Space Telescope Science Institute, which is operated by the Association of Universities for Research in Astronomy, Inc., under NASA contract NAS 5-03127 for JWST\null. Support for program JWST-AR-04695 was provided by NASA through a grant from the Space Telescope Science Institute, which is operated by the Association of Universities for Research in Astronomy, Inc., under NASA contract NAS 5-03127.

We also acknowledge the indigenous peoples of Arizona, including the Akimel O'odham (Pima) and Pee Posh (Maricopa) Indian Communities, whose care and keeping of the land has enabled us to be at ASU's Tempe campus in the Salt River Valley, where this work was conducted.
\end{acknowledgments}

\software{Astropy \citep{astropy2013, astropy2018}, GalSim \citep{galsim}, SExtractor \citep{sextractor}, SciPy \citep{scipy}}

\clearpage
\appendix
\section{Spatial and Photometric Source Validation}\label{app:validation}
The injection and recovery portion of this project used a simple 6-pixel match radius as the only requirement for a source to count as recovered: SExtractor must detect a source within 6~pixels of where it was injected. For the sake of simplicity, and to obtain a general completeness limit for our galaxy counts, this match radius serves its purpose. However, a more robust matching algorithm may be more accurate in future simulations. Previous studies have handled this differently, and some JWST completeness studies do not state their criterion at all. ComEst \citep{Chiu2016}, for example, requires a detection within one PSF FWHM and a recovered magnitude within 1.5~mag of the input. We tested our matching both positionally and photometrically and found that a magnitude check works well for compact sources but fails for extended sources, especially faint ones, and will require more testing in the future.

\begin{figure*}[hb]
\centering
\includegraphics[width=\textwidth]{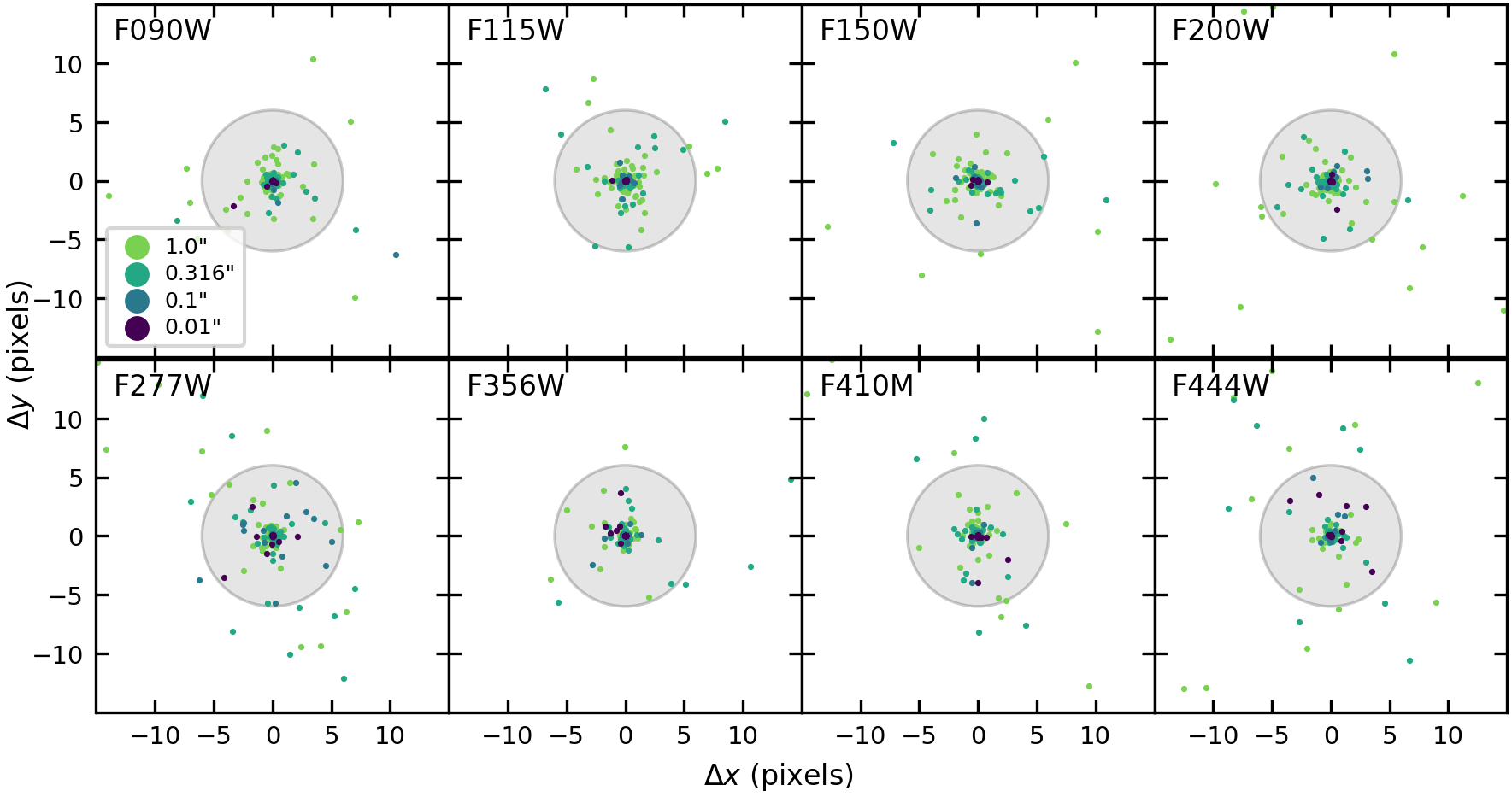}
\caption{Positional offsets between magnitude 20 injected sources and their nearest SExtractor detection, colored by effective radius. Each panel shows 400 sources, most of which overlap near the center. The shaded circle marks the 6-pixel match radius.}
\label{fig:app_dxdy}
\end{figure*}

As a test, we examined one mosaic per filter, each with an effective exposure time of several thousand seconds, and injected sources at $r_e = 0\farcs01$, $0\farcs1$, $0\farcs316$, and $1\farcs0$ and at magnitudes 20, 23, 25, 27, and 29. For every injected source, we saved the positional offset to the nearest SExtractor detection, as well as that detection's \texttt{MAG\_AUTO}.
Figure \ref{fig:app_dxdy} shows the positional offset between each magnitude 20 injected source and its nearest SExtractor detection. At this magnitude every source size is well above the detection limit, so nearly all of these matches are real recoveries. The spread grows with source size much more than with filter. Compact sources are recovered within about 1.5~pixels, while the largest sources scatter further out. The fraction of magnitude 20 sources whose nearest detection lies outside the 6-pixel radius is 0.5\%, 1.2\%, 6.1\%, and 26\% for $r_e$ of $0\farcs01$, $0\farcs1$, $0\farcs316$, and $1\farcs0$, respectively. A $1\farcs0$ source spans about 33~pixels, so blending with a neighbor can shift its detected center well past 6~pixels. Some of the 6-pixel matches are unrelated detections that happen to land near the injection site. The $1\farcs0$ sources at magnitudes 27 to 29 are almost never truly recovered, yet about 5\% of them still count as matches. This rate agrees with the expected chance of a random detection falling within 6~pixels, given the source density in our images. Because the constant floor term in our erfc fit absorbs this rate, the 50\% completeness magnitudes are barely affected.

\begin{figure*}
\centering
\includegraphics[width=\textwidth]{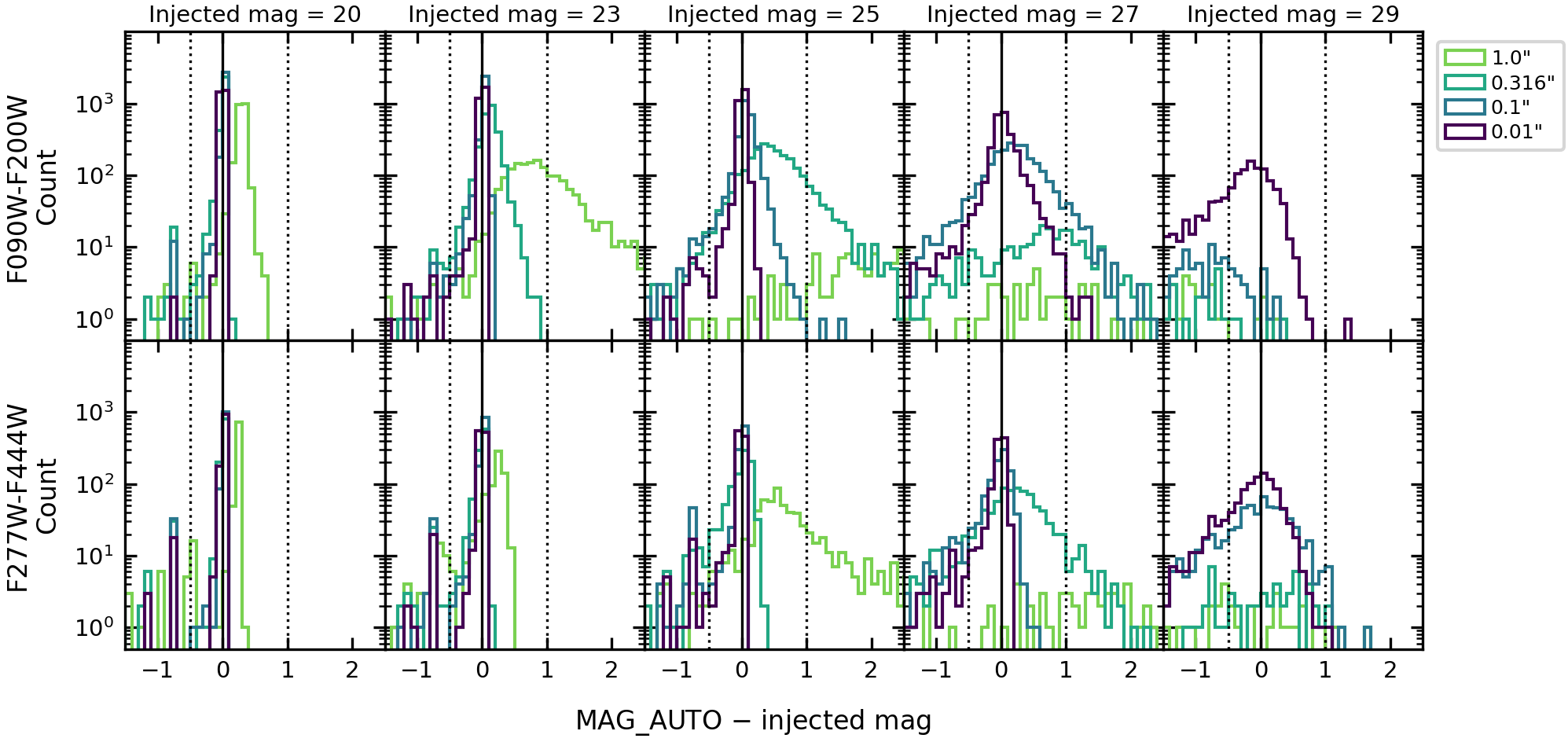}
\caption{Difference between recovered \texttt{MAG\_AUTO} and injected magnitude for sources matched within 6~pixels, colored by effective radius. Columns show each injected magnitude, and rows combine the short-wavelength (F090W--F200W, top) and long-wavelength (F277W--F444W, bottom) filters. The solid line marks zero offset, and the dotted lines mark the $-0.5$ to $+1$~mag window.}
\label{fig:app_dmag}
\end{figure*}

\begin{figure*}
\centering
\includegraphics[width=\textwidth]{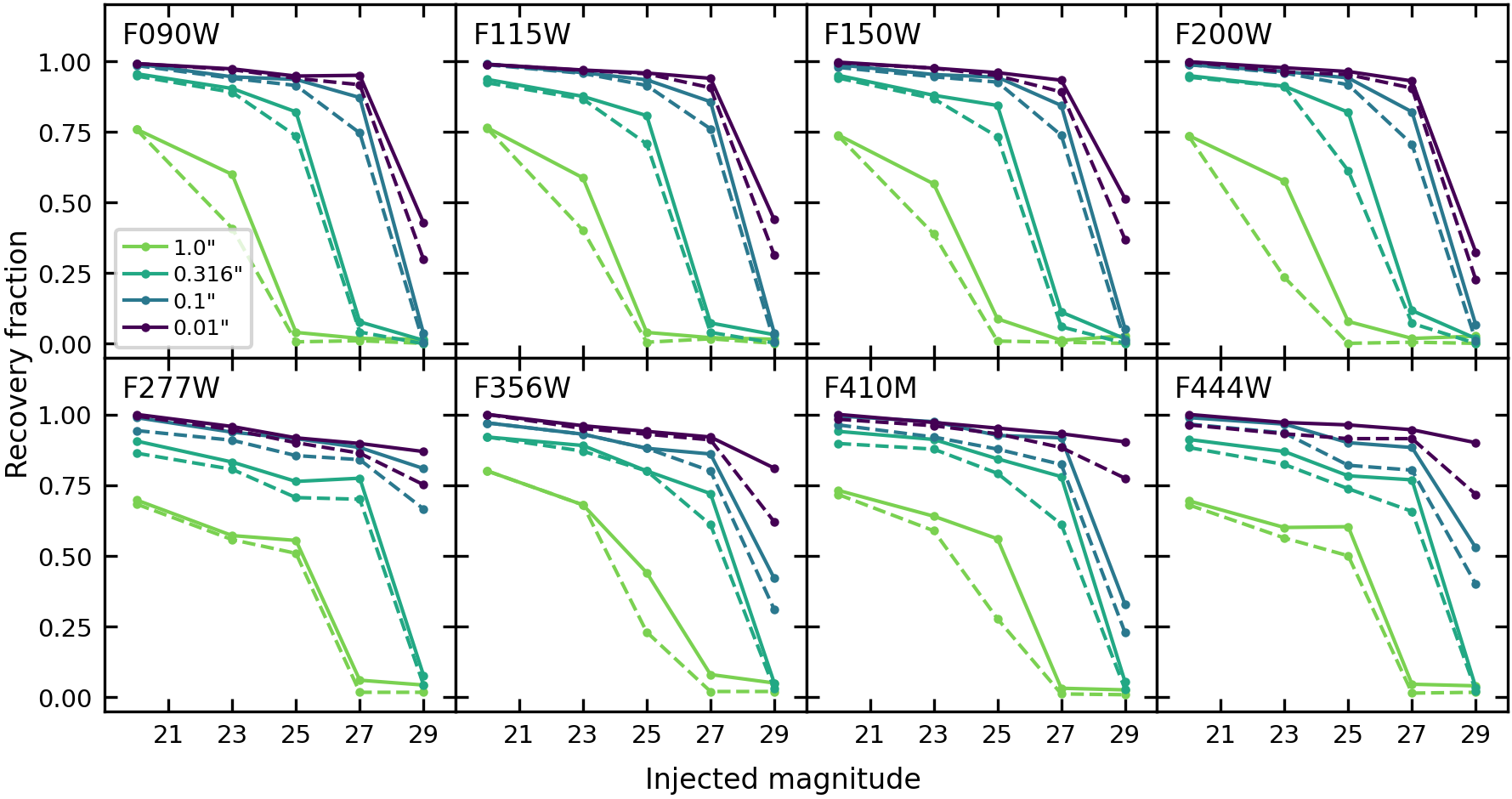}
\caption{Recovery fraction versus injected magnitude, colored by effective radius. Solid lines require only a detection within 6~pixels. Dashed lines also require \texttt{MAG\_AUTO} to fall within $-0.5$ to $+1$~mag of the injected magnitude.}
\label{fig:app_recovery}
\end{figure*}

Figure \ref{fig:app_dmag} shows the difference between the recovered \texttt{MAG\_AUTO} and the injected magnitude for every 6-pixel match. At magnitude 20, compact sources are recovered very near their injection magnitudes. The $1\farcs0$ sources are recovered but about 0.3~mag too faint in every filter. The offset comes from \texttt{MAG\_AUTO} missing the outer light of extended sources, similar to the ${\sim}0.1$~mag offset found by \citet{Leethochawalit2026}. At fainter magnitudes the offset and its spread grow for extended sources, and the growth is larger in the short-wavelength filters. For example, the median offset for $1\farcs0$ sources at magnitude 23 is about 0.8~mag in F090W--F200W and about 0.25~mag in F277W--F444W\null. At magnitudes 27 and 29, most matches are unrelated detections, so the offsets there are nearly uniform. We tested adding a magnitude window of $-0.5$ to $+1$~mag to our match requirement. The window mostly lowered recovery for faint, extended sources (Figure \ref{fig:app_recovery}), which suggests it rejected real recoveries with poorly measured \texttt{MAG\_AUTO} rather than false matches. For this reason we kept the positional match alone.


Overall, the 6-pixel match radius recovers nearly all real sources with $r_e \le 0\farcs316$ at the cost of an accidental match rate of about 5\%. This corresponds to a purity of about 95\%, comparable to the ${\sim}94$\% that \citet{Chiu2016} reported for galaxies at 50\% completeness. For these sizes, a looser match can only raise recovery, so our completeness magnitudes should be read as upper limits, and the true depths are the same or slightly brighter. For $1\farcs0$ sources, the 6-pixel radius misses some real detections, so their completeness is somewhat underestimated. Future simulations could improve on this by using a size-dependent match radius as well as by testing other galaxy morphologies, Galactic latitudes, and the effects of cosmic variance. A more rigorous matching requirement could also compare the recovered and injected fluxes within their uncertainties, measured from the pipeline (\texttt{ERR}) extension.

\clearpage
\bibliography{ref}{}

@article{sextractor,
	author = {{Bertin, E.} and {Arnouts, S.}},
	title = {SExtractor: Software for source extraction},
	DOI= "10.1051/aas:1996164",
	url= "https://doi.org/10.1051/aas:1996164",
	journal = {Astron. Astrophys. Suppl. Ser.},
	year = 1996,
	volume = 117,
	number = 2,
	pages = "393-404",
}

@article{galsim,
title = {GalSim: The modular galaxy image simulation toolkit},
journal = {Astronomy and Computing},
volume = {10},
pages = {121-150},
year = {2015},
issn = {2213-1337},
doi = {https://doi.org/10.1016/j.ascom.2015.02.002},
url = {https://www.sciencedirect.com/science/article/pii/S221313371500013X},
author = {B.T.P. Rowe and M. Jarvis and R. Mandelbaum and G.M. Bernstein and J. Bosch and M. Simet and J.E. Meyers and T. Kacprzak and R. Nakajima and J. Zuntz and H. Miyatake and J.P. Dietrich and R. Armstrong and P. Melchior and M.S.S. Gill}
}

@ARTICLE{pearls,
       author = {{Windhorst}, Rogier A. and {Cohen}, Seth H. and {Jansen}, Rolf A. and {Summers}, Jake and {Tompkins}, Scott and {Conselice}, Christopher J. and {Driver}, Simon P. and {Yan}, Haojing and {Coe}, Dan and {Frye}, Brenda and {Grogin}, Norman and {Koekemoer}, Anton and {Marshall}, Madeline A. and {O'Brien}, Rosalia and {Pirzkal}, Nor and {Robotham}, Aaron and {Ryan}, Russell E. and {Willmer}, Christopher N.~A. and {Carleton}, Timothy and {Diego}, Jose M. and {Keel}, William C. and {Porto}, Paolo and {Redshaw}, Caleb and {Scheller}, Sydney and {Wilkins}, Stephen M. and {Willner}, S.~P. and {Zitrin}, Adi and {Adams}, Nathan J. and {Austin}, Duncan and {Arendt}, Richard G. and {Beacom}, John F. and {Bhatawdekar}, Rachana A. and {Bradley}, Larry D. and {Broadhurst}, Tom and {Cheng}, Cheng and {Civano}, Francesca and {Dai}, Liang and {Dole}, Herv{\'e} and {D'Silva}, Jordan C.~J. and {Duncan}, Kenneth J. and {Fazio}, Giovanni G. and {Ferrami}, Giovanni and {Ferreira}, Leonardo and {Finkelstein}, Steven L. and {Furtak}, Lukas J. and {Gim}, Hansung B. and {Griffiths}, Alex and {Hammel}, Heidi B. and {Harrington}, Kevin C. and {Hathi}, Nimish P. and {Holwerda}, Benne W. and {Honor}, Rachel and {Huang}, Jia-Sheng and {Hyun}, Minhee and {Im}, Myungshin and {Joshi}, Bhavin A. and {Kamieneski}, Patrick S. and {Kelly}, Patrick and {Larson}, Rebecca L. and {Li}, Juno and {Lim}, Jeremy and {Ma}, Zhiyuan and {Maksym}, Peter and {Manzoni}, Giorgio and {Meena}, Ashish Kumar and {Milam}, Stefanie N. and {Nonino}, Mario and {Pascale}, Massimo and {Petric}, Andreea and {Pierel}, Justin D.~R. and {Polletta}, Maria del Carmen and {R{\"o}ttgering}, Huub J.~A. and {Rutkowski}, Michael J. and {Smail}, Ian and {Straughn}, Amber N. and {Strolger}, Louis-Gregory and {Swirbul}, Andi and {Trussler}, James A.~A. and {Wang}, Lifan and {Welch}, Brian and {B. Wyithe}, J. Stuart and {Yun}, Min and {Zackrisson}, Erik and {Zhang}, Jiashuo and {Zhao}, Xiurui},
        title = "{JWST PEARLS. Prime Extragalactic Areas for Reionization and Lensing Science: Project Overview and First Results}",
      journal = {\aj},
         year = 2023,
        month = jan,
       volume = {165},
       number = {1},
          eid = {13},
        pages = {13},
          doi = {10.3847/1538-3881/aca163},
archivePrefix = {arXiv},
       eprint = {2209.04119},
 primaryClass = {astro-ph.CO},
       adsurl = {https://ui.adsabs.harvard.edu/abs/2023AJ....165...13W}
}

@article{goisman,
doi = {10.1088/1538-3873/adfab0},
url = {https://doi.org/10.1088/1538-3873/adfab0},
year = {2025},
month = {sep},
publisher = {The American Astronomical Society},
volume = {137},
number = {9},
pages = {094501},
author = {Goisman, Zachary and Carleton, Timothy and Cohen, Seth H. and Carter, Delondrae and Windhorst, Rogier A. and O’Brien, Rosalia and Weissbluth, Eyan},
title = {SKYSURF. VIII. Modeling SKYSURF Completeness Data for Comparison to the Hubble Space Telescope Exposure Time Calculator},
journal = {Publications of the Astronomical Society of the Pacific}
}

@ARTICLE{skysurf10,
       author = {{Carter}, Delondrae D. and {Carleton}, Timothy and {Henningsen}, Daniel J. and {Windhorst}, Rogier A. and {Cohen}, Seth H. and {Tompkins}, Scott A. and {O'Brien}, Rosalia and {Koekemoer}, Anton M. and {Li}, Juno and {Goisman}, Zak and {Driver}, Simon P. and {Robotham}, Aaron S.~G. and {Jansen}, Rolf A. and {Grogin}, Norman A. and {Bellstedt}, Sabine and {Huang}, Haina and {Acharya}, Tejovrash and {Berkheimer}, Jessica M. and {Abate}, Haley and {Gelb}, Connor and {Huckabee}, Isabela and {MacKenty}, John},
        title = "{SKYSURF. X. A Novel Method for Measuring Integrated Galaxy Light}",
      journal = {\apjs},
         year = 2026,
        month = mar,
       volume = {283},
       number = {1},
          eid = {21},
        pages = {21},
          doi = {10.3847/1538-4365/ae3721},
archivePrefix = {arXiv},
       eprint = {2507.05323},
 primaryClass = {astro-ph.IM},
       adsurl = {https://ui.adsabs.harvard.edu/abs/2026ApJS..283...21C}
}

@article{Carleton_2022,
doi = {10.3847/1538-3881/ac8d02},
url = {https://doi.org/10.3847/1538-3881/ac8d02},
year = {2022},
month = {oct},
publisher = {The American Astronomical Society},
volume = {164},
number = {5},
pages = {170},
author = {Carleton, Timothy and Windhorst, Rogier A. and O’Brien, Rosalia and Cohen, Seth H. and Carter, Delondrae and Jansen, Rolf and Tompkins, Scott and Arendt, Richard G. and Caddy, Sarah and Grogin, Norman and Kenyon, Scott J. and Koekemoer, Anton and MacKenty, John and Casertano, Stefano and Davies, Luke J. M. and Driver, Simon P. and Dwek, Eli and Kashlinsky, Alexander and Miles, Nathan and Pirzkal, Nor and Robotham, Aaron and Ryan, Russell and Abate, Haley and Andras-Letanovszky, Hanga and Berkheimer, Jessica and Goisman, Zak and Henningsen, Daniel and Kramer, Darby and Rogers, Ci’mone and Swirbul, Andi},
title = {SKYSURF: Constraints on Zodiacal Light and Extragalactic Background Light through Panchromatic HST All-sky Surface-brightness Measurements: II. First Limits on Diffuse Light at 1.25, 1.4, and 1.6 μm},
journal = {The Astronomical Journal}
}

@ARTICLE{ABmag,
       author = {{Oke}, J.~B. and {Gunn}, J.~E.},
        title = "{Secondary standard stars for absolute spectrophotometry.}",
      journal = {\apj},
         year = 1983,
        month = mar,
       volume = {266},
        pages = {713-717},
          doi = {10.1086/160817},
       adsurl = {https://ui.adsabs.harvard.edu/abs/1983ApJ...266..713O}
}

@ARTICLE{skysurf1,
       author = {{Windhorst}, Rogier A. and {Carleton}, Timothy and {O'Brien}, Rosalia and {Cohen}, Seth H. and {Carter}, Delondrae and {Jansen}, Rolf and {Tompkins}, Scott and {Arendt}, Richard G. and {Caddy}, Sarah and {Grogin}, Norman and {Koekemoer}, Anton and {MacKenty}, John and {Casertano}, Stefano and {Davies}, Luke J.~M. and {Driver}, Simon P. and {Dwek}, Eli and {Kashlinsky}, Alexander and {Kenyon}, Scott J. and {Miles}, Nathan and {Pirzkal}, Nor and {Robotham}, Aaron and {Ryan}, Russell and {Abate}, Haley and {Andras-Letanovszky}, Hanga and {Berkheimer}, Jessica and {Chambers}, John and {Gelb}, Connor and {Goisman}, Zak and {Henningsen}, Daniel and {Huckabee}, Isabela and {Kramer}, Darby and {Patel}, Teerthal and {Pawnikar}, Rushabh and {Pringle}, Ewan and {Rogers}, Ci'mone and {Sherman}, Steven and {Swirbul}, Andi and {Webber}, Kaitlin},
        title = "{SKYSURF: Constraints on Zodiacal Light and Extragalactic Background Light through Panchromatic HST All-sky Surface-brightness Measurements. I. Survey Overview and Methods}",
      journal = {\aj},
         year = 2022,
        month = oct,
       volume = {164},
       number = {4},
          eid = {141},
        pages = {141},
          doi = {10.3847/1538-3881/ac82af},
archivePrefix = {arXiv},
       eprint = {2205.06214},
 primaryClass = {astro-ph.CO},
       adsurl = {https://ui.adsabs.harvard.edu/abs/2022AJ....164..141W}
}

@ARTICLE{skysurf3,
       author = {{Kramer}, Darby M. and {Carleton}, Timothy and {Cohen}, Seth H. and {Jansen}, Rolf and {Windhorst}, Rogier A. and et al.},
        title = "{SKYSURF-3: Testing Crowded Object Catalogs in the Hubble eXtreme Deep Field Mosaics to Study Sample Incompleteness from an Extragalactic Background Light Perspective}",
      journal = {The Astrophysical Journal Letters},
         year = 2022,
       volume = {940},
       number = {1},
        pages = {L15},
          doi = {10.3847/2041-8213/ac9cca}
}

@article{completeness_snigula,
    author = {Snigula, J. and Drory, N. and Bender, R. and Botzler, C. S. and Feulner, G. and Hopp, U.},
    title = {The Munich Near-Infrared Cluster Survey – IV. Biases in the completeness of near-infrared imaging data},
    journal = {Monthly Notices of the Royal Astronomical Society},
    volume = {336},
    number = {4},
    pages = {1329-1341},
    year = {2002},
    month = {11},
    issn = {0035-8711},
    doi = {10.1046/j.1365-8711.2002.05869.x},
    url = {https://doi.org/10.1046/j.1365-8711.2002.05869.x},
    eprint = {https://academic.oup.com/mnras/article-pdf/336/4/1329/3046564/336-4-1329.pdf},
}

@article{driver,
doi = {10.3847/0004-637X/827/2/108},
url = {https://doi.org/10.3847/0004-637X/827/2/108},
year = {2016},
month = {aug},
publisher = {The American Astronomical Society},
volume = {827},
number = {2},
pages = {108},
author = {Driver, Simon P. and Andrews, Stephen K. and Davies, Luke J. and Robotham, Aaron S. G. and Wright, Angus H. and Windhorst, Rogier A. and Cohen, Seth and Emig, Kim and Jansen, Rolf A. and Dunne, Loretta},
title = {MEASUREMENTS OF EXTRAGALACTIC BACKGROUND LIGHT FROM THE FAR UV TO THE FAR IR FROM DEEP GROUND- AND SPACE-BASED GALAXY COUNTS},
journal = {The Astrophysical Journal}
}

@ARTICLE{scipy,
author  = {Virtanen, Pauli and Gommers, Ralf and Oliphant, Travis E.
and Haberland, Matt and Reddy, Tyler and Cournapeau, David and Burovski, Evgeni and Peterson, Pearu and Weckesser, Warren and Bright, Jonathan and {van der Walt}, St{\'e}fan J. and Brett, Matthew and Wilson, Joshua and Millman, K. Jarrod
                 and Mayorov, Nikolay and Nelson, Andrew R. J. and Jones, Eric
                 and Kern, Robert and Larson, Eric and Carey, CJ and Polat, {\.I}lhan
                 and Feng, Yu and Moore, Eric W. and VanderPlas, Jake and Laxalde, Denis
                 and Perktold, Josef and Cimrman, Robert and Henriksen, Ian
                 and Quintero, E. A. and Harris, Charles R. and Archibald, Anne M.
                 and Ribeiro, Ant{\^o}nio H. and Pedregosa, Fabian
                 and {van Mulbregt}, Paul and {SciPy 1.0 Contributors}},
title = "{{SciPy} 1.0: Fundamental Algorithms for Scientific Computing in {Python}}",
journal = {Nature Methods},
year = {2020},
volume = {17},
pages = {261--272},
doi = {10.1038/s41592-019-0686-2}
}

@ARTICLE{astropy2013,
       author = {{Astropy Collaboration} and {Robitaille}, T.~P. and {Tollerud}, E.~J. and {Greenfield}, P. and {Droettboom}, M. and {Bray}, E. and {Aldcroft}, T. and {Davis}, M. and {Ginsburg}, A. and {Price-Whelan}, A.~M. and {Kerzendorf}, W.~E. and {Conley}, A. and {Crighton}, N. and {Barbary}, K. and {Muna}, D. and {Ferguson}, H. and {Grollier}, F. and {Parikh}, M.~M. and {Nair}, P.~H. and {G{\"u}nther}, H.~M. and {Deil}, C. and {Woillez}, J. and {Conseil}, S. and {Kramer}, R. and {Turner}, J.~E.~H. and {Singer}, L. and {Fox}, R. and {Weaver}, B.~A. and {Zabalza}, V. and {Edwards}, Z.~I. and {Azalee Bostroem}, K. and {Burke}, D.~J. and {Casey}, A.~R. and {Crawford}, S.~M. and {Dencheva}, N. and {Ely}, J. and {Jenness}, T. and {Labrie}, K. and {Lim}, P.~L. and {Pierfederici}, F. and {Pontzen}, A. and {Ptak}, A. and {Refsdal}, B. and {Servillat}, M. and {Streicher}, O.},
        title = "{Astropy: A community Python package for astronomy}",
      journal = {Astronomy and Astrophysics},
         year = 2013,
       volume = {558},
          eid = {A33},
        pages = {A33},
          doi = {10.1051/0004-6361/201322068}
}

@ARTICLE{astropy2018,
       author = {{Astropy Collaboration} and {Price-Whelan}, A.~M. and {Sip{\H o}cz}, B.~M. and {G{\"u}nther}, H.~M. and {Lim}, P.~L. and {Crawford}, S.~M. and {Conseil}, S. and {Shupe}, D.~L. and {Craig}, M.~W. and {Dencheva}, N. and {Ginsburg}, A. and {VanderPlas}, J.~T. and {Bradley}, L.~D. and {P{\'e}rez-Su{\'a}rez}, D. and {de Val-Borro}, M. and {Astropy Contributors}},
        title = "{The Astropy Project: Building an Open-science Project and Status of the v2.0 Core Package}",
      journal = {The Astronomical Journal},
         year = 2018,
       volume = {156},
       number = {3},
          eid = {123},
        pages = {123},
          doi = {10.3847/1538-3881/aabc4f}
}

@ARTICLE{rigby2023,
       author = {{Rigby}, Jane R. and {Lightsey}, Paul A. and {Garc{\'i}a Marin}, Macarena and {Bowers}, Charles W. and {Smith}, Erin C. and {Glasse}, Alistair and {McElwain}, Michael W. and {Rieke}, George H. and et al.},
        title = "{How Dark the Sky: The JWST Backgrounds}",
      journal = {Publications of the Astronomical Society of the Pacific},
         year = 2023,
       volume = {135},
       number = {1046},
          eid = {048002},
        pages = {048002},
          doi = {10.1088/1538-3873/acbcf4}
}

@article{skysurf11,
doi = {10.3847/1538-4357/ae4512},
url = {https://doi.org/10.3847/1538-4357/ae4512},
year = {2026},
month = {mar},
publisher = {The American Astronomical Society},
volume = {1000},
number = {1},
pages = {6},
author = {O’Brien, Rosalia and Arendt, Richard G. and Windhorst, Rogier A. and Acharya, Tejovrash and Calamida, Annalisa and Carleton, Timothy and Carter, Delondrae and Cohen, Seth H. and Dwek, Eli and Frye, Brenda L. and Jansen, Rolf A. and Kenyon, Scott J. and Koekemoer, Anton M. and MacKenty, John and Miller, Megan and Ortiz, Rafael and Smith, Peter C. B. and Tompkins, Scott A.},
title = {SKYSURF-11: A New Zodiacal Light Model Optimized for Optical Wavelengths},
journal = {The Astrophysical Journal}
}

@ARTICLE{skysurf9,
       author = {{Tompkins}, Scott A. and {Driver}, Simon P. and {Robotham}, Aaron S.~G. and {Windhorst}, Rogier A. and {Carter}, Delondrae and {Carleton}, Timothy and {Goisman}, Zak and {Henningsen}, Daniel and {Davies}, Luke J. and {Bellstedt}, Sabine and {D'Silva}, Jordan C.~J. and {Li}, Juno and {Cohen}, Seth H. and {Jansen}, Rolf A. and {O'Brien}, Rosalia and {Koekemoer}, Anton M. and {Grogin}, Norman and {MacKenty}, John},
        title = "{SKYSURF IX ─ the cosmic optical background from integrated galaxy light measurements}",
      journal = {\mnras},
         year = 2026,
        month = apr,
       volume = {547},
       number = {4},
          eid = {stag044},
        pages = {stag044},
          doi = {10.1093/mnras/stag044},
archivePrefix = {arXiv},
       eprint = {2507.03412},
 primaryClass = {astro-ph.CO},
       adsurl = {https://ui.adsabs.harvard.edu/abs/2026MNRAS.547ag044T}
}

@ARTICLE{jessica_paper,
       author = {{Berkheimer}, Jessica and Windhorst, Rogier A. and Jansen, Rolf A.},
        title = {in preparation},
         year = {2026}
}

@ARTICLE{ralph_paper,
       author = {{Ortiz}, Rafael and Windhorst, Rogier A. and Jansen, Rolf A.},
        title = {in preparation},
         year = {2026}
}

@article{O’Brien_2023,
doi = {10.3847/1538-3881/acccee},
url = {https://doi.org/10.3847/1538-3881/acccee},
year = {2023},
month = {may},
publisher = {The American Astronomical Society},
volume = {165},
number = {6},
pages = {237},
author = {O’Brien, Rosalia and Carleton, Timothy and Windhorst, Rogier A. and Jansen, Rolf A. and Carter, Delondrae and Tompkins, Scott and Caddy, Sarah and Cohen, Seth H. and Abate, Haley and Arendt, Richard G. and Berkheimer, Jessica and Calamida, Annalisa and Casertano, Stefano and Driver, Simon P. and Gelb, Connor and Goisman, Zak and Grogin, Norman and Henningsen, Daniel and Huckabee, Isabela and Kenyon, Scott J. and Koekemoer, Anton M. and Kramer, Darby and Mackenty, John and Robotham, Aaron and Sherman, Steven},
title = {SKYSURF-4: Panchromatic Hubble Space Telescope All-Sky Surface-brightness Measurement Methods and Results},
journal = {The Astronomical Journal}
}

@article{Gardner_2023,
doi = {10.1088/1538-3873/acd1b5},
url = {https://doi.org/10.1088/1538-3873/acd1b5},
year = {2023},
month = {jun},
publisher = {The Astronomical Society of the Pacific},
volume = {135},
number = {1048},
pages = {068001},
author = {Gardner, Jonathan P. and Mather, John C. and Abbott, Randy and Abell, James S. and Abernathy, Mark and Abney, Faith E. and Abraham, John G. and Abraham, Roberto and Abul-Huda, Yasin M. and Acton, Scott and Adams, Cynthia K. and Adams, Evan and Adler, David S. and Adriaensen, Maarten and Aguilar, Jonathan Albert and Ahmed, Mansoor and Ahmed, Nasif S. and Ahmed, Tanjira and Albat, Rüdeger and Albert, Loïc and Alberts, Stacey and Aldridge, David and Allen, Mary Marsha and Allen, Shaune S. and Altenburg, Martin and Altunc, Serhat and Alvarez, Jose Lorenzo and Álvarez-Márquez, Javier and de Oliveira, Catarina Alves and Ambrose, Leslie L. and Anandakrishnan, Satya M. and Andersen, Gregory C. and Anderson, Harry James and Anderson, Jay and Anderson, Kristen and Anderson, Sara M. and Aprea, Julio and Archer, Benita J. and Arenberg, Jonathan W. and Argyriou, Ioannis and Arribas, Santiago and Artigau, Étienne and Arvai, Amanda Rose and Atcheson, Paul and Atkinson, Charles B. and Averbukh, Jesse and Aymergen, Cagatay and Bacinski, John J. and Baggett, Wayne E. and Bagnasco, Giorgio and Baker, Lynn L. and Balzano, Vicki Ann and Banks, Kimberly A. and Baran, David A. and Barker, Elizabeth A. and Barrett, Larry K. and Barringer, Bruce O. and Barto, Allison and Bast, William and Baudoz, Pierre and Baum, Stefi and Beatty, Thomas G. and Beaulieu, Mathilde and Bechtold, Kathryn and Beck, Tracy and Beddard, Megan M. and Beichman, Charles and Bellagama, Larry and Bely, Pierre and Berger, Timothy W. and Bergeron, Louis E. and Bernier, Antoine-Darveau and Bertch, Maria D. and Beskow, Charlotte and Betz, Laura E. and Biagetti, Carl P. and Birkmann, Stephan and Bjorklund, Kurt F. and Blackwood, James D. and Blazek, Ronald Paul and Blossfeld, Stephen and Bluth, Marcel and Boccaletti, Anthony and Boegner Jr, Martin E. and Bohlin, Ralph C. and Boia, John Joseph and Böker, Torsten and Bonaventura, N. and Bond, Nicholas A. and Bosley, Kari Ann and Boucarut, Rene A. and Bouchet, Patrice and Bouwman, Jeroen and Bower, Gary and Bowers, Ariel S. and Bowers, Charles W. and Boyce, Leslye A. and Boyer, Christine T. and Boyer, Martha L. and Boyer, Michael and Boyer, Robert and Bradley, Larry D. and Brady, Gregory R. and Brandl, Bernhard R. and Brannen, Judith L. and Breda, David and Bremmer, Harold G. and Brennan, David and Bresnahan, Pamela A. and Bright, Stacey N. and Broiles, Brian J. and Bromenschenkel, Asa and Brooks, Brian H. and Brooks, Keira J. and Brown, Bob and Brown, Bruce and Brown, Thomas M. and Bruce, Barry W. and Bryson, Jonathan G. and Bujanda, Edwin D. and Bullock, Blake M. and Bunker, A. J. and Bureo, Rafael and Burt, Irving J. and Bush, James Aaron and Bushouse, Howard A. and Bussman, Marie C. and Cabaud, Olivier and Cale, Steven and Calhoon, Charles D. and Calvani, Humberto and Canipe, Alicia M. and Caputo, Francis M. and Cara, Mihai and Carey, Larkin and Case, Michael Eli and Cesari, Thaddeus and Cetorelli, Lee D. and Chance, Don R. and Chandler, Lynn and Chaney, Dave and Chapman, George N. and Charlot, S. and Chayer, Pierre and Cheezum, Jeffrey I. and Chen, Bin and Chen, Christine H. and Cherinka, Brian and Chichester, Sarah C. and Chilton, Zachary S. and Chittiraibalan, Dharini and Clampin, Mark and Clark, Charles R. and Clark, Kerry W. and Clark, Stephanie M. and Claybrooks, Edward E. and Cleveland, Keith A. and Cohen, Andrew L. and Cohen, Lester M. and Colón, Knicole D. and Coleman, Benee L. and Colina, Luis and Comber, Brian J. and Comeau, Thomas M. and Comer, Thomas and Reis, Alain Conde and Connolly, Dennis C. and Conroy, Kyle E. and Contos, Adam R. and Contreras, James and Cook, Neil J. and Cooper, James L. and Cooper, Rachel Aviva and Correia, Michael F. and Correnti, Matteo and Cossou, Christophe and Costanza, Brian F. and Coulais, Alain and Cox, Colin R. and Coyle, Ray T. and Cracraft, Misty M. and Crew, Keith A. and Curtis, Gary J. and Cusveller, Bianca and Maciel, Cleyciane Da Costa and Dailey, Christopher T. and Daugeron, Frédéric and Davidson, Greg S. and Davies, James E. and Davis, Katherine Anne and Davis, Michael S. and Day, Ratna and de Chambure, Daniel and de Jong, Pauline and De Marchi, Guido and Dean, Bruce H. and Decker, John E. and Delisa, Amy S. and Dell, Lawrence C. and Dellagatta, Gail and Dembinska, Franciszka and Demosthenes, Sandor and Dencheva, Nadezhda M. and Deneu, Philippe and DePriest, William W. and Deschenes, Jeremy and Dethienne, Nathalie and Detre, Örs Hunor and Diaz, Rosa Izela and Dicken, Daniel and DiFelice, Audrey S. and Dillman, Matthew and Disharoon, Maureen O. and Dixon, William V. and Doggett, Jesse B. and Dominguez, Keisha L. and Donaldson, Thomas S. and Doria-Warner, Cristina M. and Santos, Tony Dos and Doty, Heather and Douglas, Jr, Robert E. and Doyon, René and Dressler, Alan and Driggers, Jennifer and Driggers, Phillip A. and Dunn, Jamie L. and DuPrie, Kimberly C. and Dupuis, Jean and Durning, John and Dutta, Sanghamitra B. and Earl, Nicholas M. and Eccleston, Paul and Ecobichon, Pascal and Egami, Eiichi and Ehrenwinkler, Ralf and Eisenhamer, Jonathan D. and Eisenhower, Michael and Eisenstein, Daniel J. and El Hamel, Zaky and Elie, Michelle L. and Elliott, James and Elliott, Kyle Wesley and Engesser, Michael and Espinoza, Néstor and Etienne, Odessa and Etxaluze, Mireya and Evans, Leah and Fabreguettes, Luce and Falcolini, Massimo and Falini, Patrick R. and Fatig, Curtis and Feeney, Matthew and Feinberg, Lee D. and Fels, Raymond and Ferdous, Nazma and Ferguson, Henry C. and Ferrarese, Laura and Ferreira, Marie-Héléne and Ferruit, Pierre and Ferry, Malcolm and Filippazzo, Joseph Charles and Firre, Daniel and Fix, Mees and Flagey, Nicolas and Flanagan, Kathryn A. and Fleming, Scott W. and Florian, Michael and Flynn, James R. and Foiadelli, Luca and Fontaine, Mark R. and Fontanella, Erin Marie and Forshay, Peter Randolph and Fortner, Elizabeth A. and Fox, Ori D. and Framarini, Alexandro P. and Francisco, John I. and Franck, Randy and Franx, Marijn and Franz, David E. and Friedman, Scott D. and Friend, Katheryn E. and Frost, James R. and Fu, Henry and Fullerton, Alexander W. and Gaillard, Lionel and Galkin, Sergey and Gallagher, Ben and Galyer, Anthony D. and García Marín, Macarena and Gardner, Lisa E. and Garland, Dennis and Garrett, Bruce Albert and Gasman, Danny and Gáspár, András and Gastaud, René and Gaudreau, Daniel and Gauthier, Peter Timothy and Geers, Vincent and Geithner, Paul H. and Gennaro, Mario and Gerber, John and Gereau, John C. and Giampaoli, Robert and Giardino, Giovanna and Gibbons, Paul C. and Gilbert, Karoline and Gilman, Larry and Girard, Julien H. and Giuliano, Mark E. and Gkountis, Konstantinos and Glasse, Alistair and Glassmire, Kirk Zachary and Glauser, Adrian Michael and Glazer, Stuart D. and Goldberg, Joshua and Golimowski, David A. and Gonzaga, Shireen P. and Gordon, Karl D. and Gordon, Shawn J. and Goudfrooij, Paul and Gough, Michael J. and Graham, Adrian J. and Grau, Christopher M. and Green, Joel David and Greene, Gretchen R. and Greene, Thomas P. and Greenfield, Perry E. and Greenhouse, Matthew A. and Greve, Thomas R. and Greville, Edgar M. and Grimaldi, Stefano and Groe, Frank E. and Groebner, Andrew and Grumm, David M. and Grundy, Timothy and Güdel, Manuel and Guillard, Pierre and Guldalian, John and Gunn, Christopher A. and Gurule, Anthony and Gutman, Irvin Meyer and Guy, Paul D. and Guyot, Benjamin and Hack, Warren J. and Haderlein, Peter and Hagan, James B. and Hagedorn, Andria and Hainline, Kevin and Haley, Craig and Hami, Maryam and Hamilton, Forrest Clifford and Hammann, Jeffrey and Hammel, Heidi B. and Hanley, Christopher J. and Hansen, Carl August and Hardy, Bruce and Harnisch, Bernd and Harr, Michael Hunter and Harris, Pamela and Hart, Jessica Ann and Hartig, George F. and Hasan, Hashima and Hashim, Kathleen Marie and Hashimoto, Ryan and Haskins, Sujee J. and Hawkins, Robert Edward and Hayden, Brian and Hayden, William L. and Healy, Mike and Hecht, Karen and Heeg, Vince J. and Hejal, Reem and Helm, Kristopher A. and Hengemihle, Nicholas J. and Henning, Thomas and Henry, Alaina and Henry, Ronald L. and Henshaw, Katherine and Hernandez, Scarlin and Herrington, Donald C. and Heske, Astrid and Hesman, Brigette Emily and Hickey, David L. and Hilbert, Bryan N. and Hines, Dean C. and Hinz, Michael R. and Hirsch, Michael and Hitcho, Robert S. and Hodapp, Klaus and Hodge, Philip E. and Hoffman, Melissa and Holfeltz, Sherie T. and Holler, Bryan Jason and Hoppa, Jennifer Rose and Horner, Scott and Howard, Joseph M. and Howard, Richard J. and Huber, Jean M. and Hunkeler, Joseph S. and Hunter, Alexander and Hunter, David Gavin and Hurd, Spencer W. and Hurst, Brendan J. and Hutchings, John B. and Hylan, Jason E. and Ignat, Luminita Ilinca and Illingworth, Garth and Irish, Sandra M. and Isaacs III, John C. and Jackson Jr, Wallace C. and Jaffe, Daniel T. and Jahic, Jasmin and Jahromi, Amir and Jakobsen, Peter and James, Bryan and James, John C. and James, LeAndrea Rae and Jamieson, William Brian and Jandra, Raymond D. and Jayawardhana, Ray and Jedrzejewski, Robert and Jeffers, Basil S. and Jensen, Peter and Joanne, Egges and Johns, Alan T. and Johnson, Carl A. and Johnson, Eric L. and Johnson, Patricia and Johnson, Phillip Stephen and Johnson, Thomas K. and Johnson, Timothy W. and Johnstone, Doug and Jollet, Delphine and Jones, Danny P. and Jones, Gregory S. and Jones, Olivia C. and Jones, Ronald A. and Jones, Vicki and Jordan, Ian J. and Jordan, Margaret E. and Jue, Reginald and Jurkowski, Mark H. and Justis, Grant and Justtanont, Kay and Kaleida, Catherine C. and Kalirai, Jason S. and Kalmanson, Phillip Cabrales and Kaltenegger, Lisa and Kammerer, Jens and Kan, Samuel K. and Kanarek, Graham Childs and Kao, Shaw-Hong and Karakla, Diane M. and Karl, Hermann and Kassin, Susan A. and Kauffman, David D. and Kavanagh, Patrick and Kelley, Leigh L. and Kelly, Douglas M. and Kendrew, Sarah and Kennedy, Herbert V. and Kenny, Deborah A. and Keski-Kuha, Ritva A. and Keyes, Charles D. and Khan, Ali and Kidwell, Richard C. and Kimble, Randy A. and King, James S. and King, Richard C. and Kinzel, Wayne M. and Kirk, Jeffrey R. and Kirkpatrick, Marc E. and Klaassen, Pamela and Klingemann, Lana and Klintworth, Paul U. and Knapp, Bryan Adam and Knight, Scott and Knollenberg, Perry J. and Knutsen, Daniel Mark and Koehler, Robert and Koekemoer, Anton M. and Kofler, Earl T. and Kontson, Vicki L. and Kovacs, Aiden Rose and Kozhurina-Platais, Vera and Krause, Oliver and Kriss, Gerard A. and Krist, John and Kristoffersen, Monica R. and Krogel, Claudia and Krueger, Anthony P. and Kulp, Bernard A. and Kumari, Nimisha and Kwan, Sandy W. and Kyprianou, Mark and Labador, Aurora Gadiano and Labiano, Álvaro and Lafrenière, David and Lagage, Pierre-Olivier and Laidler, Victoria G. and Laine, Benoit and Laird, Simon and Lajoie, Charles-Philippe and Lallo, Matthew D. and Lam, May Yen and LaMassa, Stephanie Marie and Lambros, Scott D. and Lampenfield, Richard Joseph and Lander, Matthew Ed and Langston, James Hutton and Larson, Kirsten and Larson, Melora and LaVerghetta, Robert Joseph and Law, David R. and Lawrence, Jon F. and Lee, David W. and Lee, Janice and Lee, Yat-Ning Paul and Leisenring, Jarron and Leveille, Michael Dunlap and Levenson, Nancy A. and Levi, Joshua S. and Levine, Marie B. and Lewis, Dan and Lewis, Jake and Lewis, Nikole and Libralato, Mattia and Lidon, Norbert and Liebrecht, Paula Louisa and Lightsey, Paul and Lilly, Simon and Lim, Frederick C. and Lim, Pey Lian and Ling, Sai-Kwong and Link, Lisa J. and Link, Miranda Nicole and Lipinski, Jamie L. and Liu, XiaoLi and Lo, Amy S. and Lobmeyer, Lynette and Logue, Ryan M. and Long, Chris A. and Long, Douglas R. and Long, Ilana D. and Long, Knox S. and López-Caniego, Marcos and Lotz, Jennifer M. and Love-Pruitt, Jennifer M. and Lubskiy, Michael and Luers, Edward B. and Luetgens, Robert A. and Luevano, Annetta J. and G. Flores Lui, Sarah Marie and Lund III, James M. and Lundquist, Ray A. and Lunine, Jonathan and Lützgendorf, Nora and Lynch, Richard J. and MacDonald, Alex J. and MacDonald, Kenneth and Macias, Matthew J. and Macklis, Keith I. and Maghami, Peiman and Maharaja, Rishabh Y. and Maiolino, Roberto and Makrygiannis, Konstantinos G. and Malla, Sunita Giri and Malumuth, Eliot M. and Manjavacas, Elena and Marini, Andrea and Marrione, Amanda and Marston, Anthony and Martel, André R and Martin, Didier and Martin, Peter G. and Martinez, Kristin L. and Maschmann, Marc and Masci, Gregory L. and Masetti, Margaret E. and Maszkiewicz, Michael and Matthews, Gary and Matuskey, Jacob E. and McBrayer, Glen A. and McCarthy, Donald W. and McCaughrean, Mark J. and McClare, Leslie A. and McClare, Michael D. and McCloskey, John C. and McClurg, Taylore D. and McCoy, Martin and McElwain, Michael W. and McGregor, Roy D. and McGuffey, Douglas B. and McKay, Andrew G. and McKenzie, William K. and McLean, Brian and McMaster, Matthew and McNeil, Warren and De Meester, Wim and Mehalick, Kimberly L. and Meixner, Margaret and Meléndez, Marcio and Menzel, Michael P. and Menzel, Michael T. and Merz, Matthew and Mesterharm, David D. and Meyer, Michael R. and Meyett, Michele L. and Meza, Luis E. and Midwinter, Calvin and Milam, Stefanie N. and Miller, Jay Todd and Miller, William C. and Miskey, Cherie L. and Misselt, Karl and Mitchell, Eileen P. and Mohan, Martin and Montoya, Emily E. and Moran, Michael J. and Morishita, Takahiro and Moro-Martín, Amaya and Morrison, Debra L. and Morrison, Jane and Morse, Ernie C. and Moschos, Michael and Moseley, S. H. and Mosier, Gary E. and Mosner, Peter and Mountain, Matt and Muckenthaler, Jason S. and Mueller, Donald G. and Mueller, Migo and Muhiem, Daniella and Mühlmann, Prisca and Mullally, Susan Elizabeth and Mullen, Stephanie M. and Munger, Alan J and Murphy, Jess and Murray, Katherine T. and Muzerolle, James C. and Mycroft, Matthew and Myers, Andrew and Myers, Carey R. and R. Myers, Fred Richard and Myers, Richard and Myrick, Kaila and Nagle, IV, Adrian F. and Nayak, Omnarayani and Naylor, Bret and Neff, Susan G. and Nelan, Edmund P. and Nella, John and Nguyen, Duy Tuong and Nguyen, Michael N. and Nickson, Bryony and Nidhiry, John Joseph and Niedner, Malcolm B. and Nieto-Santisteban, Maria and Nikolov, Nikolay K. and Nishisaka, Mary Ann and Noriega-Crespo, Alberto and Nota, Antonella and O’Mara, Robyn C. and Oboryshko, Michael and O’Brien, Marcus B. and Ochs, William R. and Offenberg, Joel D. and Ogle, Patrick Michael and Ohl, Raymond G. and Olmsted, Joseph Hamden and Osborne, Shannon Barbara and O’Shaughnessy, Brian Patrick and Östlin, Göran and O’Sullivan, Brian and Otor, O. Justin and Ottens, Richard and Ouellette, Nathalie N.-Q. and Outlaw, Daria J. and Owens, Beverly A. and Pacifici, Camilla and Page, James Christophe and Paranilam, James G. and Park, Sang and Parrish, Keith A. and Paschal, Laura and Patapis, Polychronis and Patel, Jignasha and Patrick, Keith and Pattishall Jr, Robert A. and Paul, Douglas William and Paul, Shirley J. and Pauly, Tyler Andrew and Pavlovsky, Cheryl M. and Peña-Guerrero, Maria and Pedder, Andrew H. and Peek, Matthew Weldon and Pelham, Patricia A. and Penanen, Konstantin and Perriello, Beth A. and Perrin, Marshall D. and Perrine, Richard F. and Perrygo, Chuck and Peslier, Muriel and Petach, Michael and Peterson, Karla A. and Pfarr, Tom and Pierson, James M. and Pietraszkiewicz, Martin and Pilchen, Guy and Pipher, Judy L. and Pirzkal, Norbert and Pitman, Joseph T. and Player, Danielle M. and Plesha, Rachel and Plitzke, Anja and Pohner, John A. and Poletis, Karyn Konstantin and Pollizzi, Joseph A. and Polster, Ethan and Pontius, James T. and Pontoppidan, Klaus and Porges, Susana C. and Potter, Gregg D. and Prescott, Stephen and Proffitt, Charles R. and Pueyo, Laurent and Quispe Neira, Irma Aracely and Radich, Armando and Rager, Reiko T. and Rameau, Julien and Ramey, Deborah D. and Alarcon, Rafael Ramos and Rampini, Riccardo and Rapp, Robert and Rashford, Robert A. and Rauscher, Bernard J. and Ravindranath, Swara and Rawle, Timothy and Rawlings, Tynika N. and Ray, Tom and Regan, Michael W. and Rehm, Brian and Rehm, Kenneth D. and Reid, Neill and Reis, Carl A. and Renk, Florian and Reoch, Tom B. and Ressler, Michael and Rest, Armin W. and Reynolds, Paul J. and Richon, Joel G. and Richon, Karen V. and Ridgaway, Michael and Riedel, Adric Richard and Rieke, George H. and Rieke, Marcia J. and Rifelli, Richard E. and Rigby, Jane R. and Riggs, Catherine S. and Ringel, Nancy J. and Ritchie, Christine E. and Rix, Hans-Walter and Robberto, Massimo and Robinson, Gregory L. and Robinson, Michael S. and Robinson, Orion and Rock, Frank W. and Rodriguez, David R. and del Pino, Bruno Rodríguez and Roellig, Thomas and Rohrbach, Scott O. and Roman, Anthony J. and Romelfanger, Frederick J. and Romo Jr, Felipe P. and Rosales, Jose J. and Rose, Perry and Roteliuk, Anthony F. and Roth, Marc N. and Rothwell, Braden Quinn and Rouzaud, Sylvain and Rowe, Jason and Rowlands, Neil and Roy, Arpita and Royer, Pierre and Rui, Chunlei and Rumler, Peter and Rumpl, William and Russ, Melissa L. and Ryan, Michael B. and Ryan, Richard M. and Saad, Karl and Sabata, Modhumita and Sabatino, Rick and Sabbi, Elena and Sabelhaus, Phillip A. and Sabia, Stephen and Sahu, Kailash C. and Saif, Babak N. and Salvignol, Jean-Christophe and Samara-Ratna, Piyal and Samuelson, Bridget S. and Sanders, Felicia A. and Sappington, Bradley and Sargent, B. A. and Sauer, Arne and Savadkin, Bruce J. and Sawicki, Marcin and Schappell, Tina M. and Scheffer, Caroline and Scheithauer, Silvia and Scherer, Ron and Schiff, Conrad and Schlawin, Everett and Schmeitzky, Olivier and Schmitz, Tyler S. and Schmude, Donald J. and Schneider, Analyn and Schreiber, Jürgen and Schroeven-Deceuninck, Hilde and Schultz, John J. and Schwab, Ryan and Schwartz, Curtis H. and Scoccimarro, Dario and Scott, John F. and Scott, Michelle B. and Seaton, Bonita L. and Seely, Bruce S. and Seery, Bernard and Seidleck, Mark and Sembach, Kenneth and Shanahan, Clare Elizabeth and Shaughnessy, Bryan and Shaw, Richard A. and Shay, Christopher Michael and Sheehan, Even and Sheth, Kartik and Shih, Hsin-Yi and Shivaei, Irene and Siegel, Noah and Sienkiewicz, Matthew G. and Simmons, Debra D. and Simon, Bernard P. and Sirianni, Marco and Sivaramakrishnan, Anand and Slade, Jeffrey E. and Sloan, G. C. and Slocum, Christine E. and Slowinski, Steven E. and Smith, Corbett T. and Smith, Eric P. and Smith, Erin C. and Smith, Koby and Smith, Robert and Smith, Stephanie J. and Smolik, John L. and Soderblom, David R. and Sohn, Sangmo Tony and Sokol, Jeff and Sonneborn, George and Sontag, Christopher D. and Sooy, Peter R. and Soummer, Remi and Southwood, Dana M. and Spain, Kay and Sparmo, Joseph and Speer, David T. and Spencer, Richard and Sprofera, Joseph D. and Stallcup, Scott S. and Stanley, Marcia K. and Stansberry, John A. and Stark, Christopher C. and Starr, Carl W. and Stassi, Diane Y. and Steck, Jane A. and Steeley, Christine D. and Stephens, Matthew A. and Stephenson, Ralph J. and Stewart, Alphonso C. and Stiavelli, Massimo and Jr, Hervey Stockman and Strada, Paolo and Straughn, Amber N. and Streetman, Scott and Strickland, David Kendal and Strobele, Jingping F. and Stuhlinger, Martin and Stys, Jeffrey Edward and Such, Miguel and Sukhatme, Kalyani and Sullivan, Joseph F. and Sullivan, Pamela C. and Sumner, Sandra M. and Sun, Fengwu and Sunnquist, Benjamin Dale and Swade, Daryl Allen and Swam, Michael S. and Swenton, Diane F. and Swoish, Robby A. and Tam Litten, Oi In and Tamas, Laszlo and Tao, Andrew and Taylor, David K. and Taylor, Joanna M. and Plate, Maurice te and Van Tea, Mason and Teague, Kelly K. and Telfer, Randal C. and Temim, Tea and Texter, Scott C. and Thatte, Deepashri G. and Thompson, Christopher Lee and Thompson, Linda M. and Thomson, Shaun R. and Thronson, Harley and Tierney, C. M. and Tikkanen, Tuomo and Tinnin, Lee and Tippet, William Thomas and Todd, Connor William and Tran, Hien D. and Trauger, John and Trejo, Edwin Gregorio and Vinh Truong, Justin Hoang and Tsukamoto, Christine L. and Tufail, Yasir and Tumlinson, Jason and Tustain, Samuel and Tyra, Harrison and Ubeda, Leonardo and Underwood, Kelli and Uzzo, Michael A. and Vaclavik, Steven and Valenduc, Frida and Valenti, Jeff A. and Van Campen, Julie and van de Wetering, Inge and Van Der Marel, Roeland P. and van Haarlem, Remy and Vandenbussche, Bart and van Dishoeck, Ewine F. and Vanterpool, Dona D. and Vernoy, Michael R. and Vila Costas, Maria Begoña and Volk, Kevin and Voorzaat, Piet and Voyton, Mark F. and Vydra, Ekaterina and Waddy, Darryl J. and Waelkens, Christoffel and Wahlgren, Glenn Michael and Walker Jr, Frederick E. and Wander, Michel and Warfield, Christine K. and Warner, Gerald and Wasiak, Francis C. and Wasiak, Matthew F. and Wehner, James and Weiler, Kevin R. and Weilert, Mark and Weiss, Stanley B. and Wells, Martyn and Welty, Alan D. and Wheate, Lauren and Wheeler, Thomas P. and White, Christy L. and Whitehouse, Paul and Whiteleather, Jennifer Margaret and Whitman, William Russell and Williams, Christina C. and Willmer, Christopher N. A. and Willott, Chris J. and Willoughby, Scott P. and Wilson, Andrew and Wilson, Debra and Wilson, Donna V. and Windhorst, Rogier and Wislowski, Emily Christine and Wolfe, David J. and Wolfe, Michael A. and Wolff, Schuyler and Wondel, Amancio and Woo, Cindy and Woods, Robert T. and Worden, Elaine and Workman, William and Wright, Gillian S. and Wu, Carl and Wu, Chi-Rai and Wun, Dakin D. and Wymer, Kristen B. and Yadetie, Thomas and Yan, Isabelle C. and Yang, Keith C. and Yates, Kayla L. and Yeager, Christopher R. and Yerger, Ethan John and Young, Erick T. and Young, Gary and Yu, Gene and Yu, Susan and Zak, Dean S. and Zeidler, Peter and Zepp, Robert and Zhou, Julia and Zincke, Christian A. and Zonak, Stephanie and Zondag, Elisabeth},
title = {The James Webb Space Telescope Mission},
journal = {Publications of the Astronomical Society of the Pacific}
}

@software{Bushouse2022,
  author    = {Bushouse, Howard and Eisenhamer, Jonathan and Dencheva, Nadia
               and Davies, James and Greenfield, Perry and Morrison, Jane
               and Hodge, Phil and Simon, Bernie and Grumm, David and
               Droettboom, Michael and Slavich, Edward and Sosey, Megan
               and Pauly, Tyler and Miller, Todd and Jedrzejewski, Robert
               and Hack, Warren and Davis, David and Crawford, Steven
               and Law, David and Gordon, Karl and Regan, Michael
               and Cara, Mihai and MacDonald, Ken and Bradley, Larry
               and Shanahan, Clare and Jamieson, William and Teodoro, Mairan
               and Williams, Thomas and Pena-Guerrero, Maria},
  title     = {{JWST Calibration Pipeline}},
  year      = {2025},
  version   = {1.20.2},
  doi       = {10.5281/zenodo.17515973},
  url       = {https://zenodo.org/records/17515973}
}

@software{DSilva2025,
  author    = {{D'Silva}, Jordan},
  title     = {{JUMPROPE}},
  year      = {2025},
  version   = {1.3.2},
  doi       = {10.5281/zenodo.15086450},
  url       = {https://zenodo.org/records/15086450}
}

@article{Robotham2018,
  author  = {Robotham, A. S. G. and Davies, L. J. M. and Driver, S. P.
             and Koushan, S. and Taranu, D. S. and Casura, S. and Liske, J.},
  title   = {{ProFound}: Source Extraction and Application to Modern Survey Data},
  journal = {Monthly Notices of the Royal Astronomical Society},
  year    = {2018},
  volume  = {476},
  number  = {3},
  pages   = {3137--3159},
  archivePrefix = {arXiv},
  eprint  = {1802.00937}
}

@book{tukey1977,
  author    = {Tukey, John W.},
  title     = {Exploratory Data Analysis},
  publisher = {Addison-Wesley},
  address   = {Reading, MA},
  year      = {1977}
}

@article{Fruchter_2002,
   title={Drizzle: A Method for the Linear Reconstruction of Undersampled Images},
   volume={114},
   ISSN={1538-3873},
   url={http://dx.doi.org/10.1086/338393},
   DOI={10.1086/338393},
   number={792},
   journal={Publications of the Astronomical Society of the Pacific},
   publisher={IOP Publishing},
   author={Fruchter, A. S. and Hook, R. N.},
   year={2002},
   month=Feb, pages={144--152} }

@INPROCEEDINGS{Fruchter_2010,
       author = {{Fruchter}, A.~S. and {et al.}},
        title = "{BetaDrizzle: A Redesign of the MultiDrizzle Package}",
    booktitle = {2010 Space Telescope Science Institute Calibration Workshop},
         year = 2010,
        month = jul,
        pages = {382-387},
       adsurl = {https://ui.adsabs.harvard.edu/abs/2010bdrz.conf..382F}
}

@article{Galametz_2013,
doi = {10.1088/0067-0049/206/2/10},
url = {https://doi.org/10.1088/0067-0049/206/2/10},
year = {2013},
month = {may},
publisher = {The American Astronomical Society},
volume = {206},
number = {2},
pages = {10},
author = {Galametz, Audrey and Grazian, Andrea and Fontana, Adriano and Ferguson, Henry C. and Ashby, M. L. N. and Barro, Guillermo and Castellano, Marco and Dahlen, Tomas and Donley, Jennifer L. and Faber, Sandy M. and Grogin, Norman and Guo, Yicheng and Huang, Kuang-Han and Kocevski, Dale D. and Koekemoer, Anton M. and Lee, Kyoung-Soo and McGrath, Elizabeth J. and Peth, Michael and Willner, S. P. and Almaini, Omar and Cooper, Michael and Cooray, Asantha and Conselice, Christopher J. and Dickinson, Mark and Dunlop, James S. and Fazio, G. G. and Foucaud, Sebastien and Gardner, Jonathan P. and Giavalisco, Mauro and Hathi, N. P. and Hartley, Will G. and Koo, David C. and Lai, Kamson and de Mello, Duilia F. and McLure, Ross J. and Lucas, Ray A. and Paris, Diego and Pentericci, Laura and Santini, Paola and Simpson, Chris and Sommariva, Veronica and Targett, Thomas and Weiner, Benjamin J. and Wuyts, Stijn and the CANDELS team},
title = {CANDELS MULTIWAVELENGTH CATALOGS: SOURCE IDENTIFICATION AND
                    PHOTOMETRY IN THE CANDELS UKIDSS ULTRA-DEEP SURVEY FIELD},
journal = {The Astrophysical Journal Supplement Series}
}

@ARTICLE{Chiu2016,
       author = {{Chiu}, I-Non and {Desai}, Shantanu and {Liu}, Jiayi},
        title = "{ComEst: a Completeness Estimator of Source Extraction on Astronomical Imaging}",
      journal = {Astronomy and Computing},
         year = 2016,
       volume = {16},
        pages = {79},
       eprint = {1605.02650},
       adsurl = {https://ui.adsabs.harvard.edu/abs/2016A&C....16...79C}
}

@misc{leethochawalit2026,
      title={Beyond UV: Rest-frame B-band and Apparent Luminosity Functions of z=5-9 Galaxies}, 
      author={Nicha Leethochawalit and Takahiro Morishita and Tirawut Worrakitpoonpon and Michele Trenti},
      year={2026},
      eprint={2601.09948},
      archivePrefix={arXiv},
      primaryClass={astro-ph.GA},
      url={https://arxiv.org/abs/2601.09948}, 
}

@BOOK{Howell2006,
    author = {{Howell}, Steve B.},
     title = "{Handbook of CCD Astronomy}",
   edition = {2nd},
 publisher = {Cambridge University Press},
      year = 2006
}
\bibliographystyle{aasjournalv7}

\begin{deluxetable*}{cclcccccc}
\tabletypesize{\tiny}
\tablecaption{NIRCam Mosaics Used in This Work \label{tab:fields}}
\tablehead{
\colhead{Filter} & \colhead{Program-Obs-Visit} & \colhead{Target} & \colhead{RA} & \colhead{Dec} & \colhead{\texttt{EFFEXPTM}} & \colhead{$N_{\rm dither}$} & \colhead{Readout} & \colhead{Background}
}
\startdata
F090W & 01063-002-001 & ECLIPTIC-COLD-ATTITUDE & 188.97693 & 4.9356900 & 1868 & 17 & MEDIUM8 & 0.274 \\
F090W & 01176-281-001 & PLCK-G191.24+62.04 & 161.17750 & 33.848170 & 2491 & 4 & MEDIUM8 & 0.240 \\
F090W & 01181-003-001 & GOODS-N-MEDIUM03 & 189.04655 & 62.261010 & 3092 & 6 & MEDIUM8 & 0.174 \\
F090W & 01176-131-001 & WFC3-ERS-FIELD & 53.176650 & -27.702200 & 3779 & 4 & MEDIUM8 & 0.209 \\
F090W & 01208-008-001 & MACSJ1149+2223 & 177.39937 & 22.398270 & 6399 & 6 & SHALLOW4 & 0.250 \\
F090W & 01764-001-001 & J1007+2115 & 151.99277 & 21.258110 & 7537 & 9 & SHALLOW4 & 0.341 \\
F090W & 01063-002-002 & ECLIPTIC-COLD-ATTITUDE & 188.97693 & 4.9356900 & 8718 & 17 & MEDIUM8 & 0.273 \\
F090W & 01180-011-001 & POINTINGTWO-C & 53.185210 & -27.785700 & 10994 & 4 & DEEP8 & 0.193 \\
F115W & 01840-043-001 & J0217-0208 & 34.340010 & -2.1479900 & 344 & 4 & RAPID & 0.274 \\
F115W & 01448-007-001 & HIGHZODI-DOY117 & 129.97792 & 18.476690 & 451 & 3 & SHALLOW4 & 0.445 \\
F115W & 01840-002-001 & J1211-0118 & 182.90463 & -1.3045800 & 644 & 4 & BRIGHT1 & 0.292 \\
F115W & 01840-008-001 & SDF-LBG-ID34 & 200.94065 & 27.547580 & 816 & 4 & BRIGHT1 & 0.209 \\
F115W & 01727-151-001 & CWEBTILE-6-18 & 150.34412 & 1.8706200 & 1031 & 4 & SHALLOW4 & 0.275 \\
F115W & 01233-002-001 & I-ZW-18-NIRCAM & 143.50875 & 55.240280 & 1245 & 4 & SHALLOW4 & 0.220 \\
F115W & 01063-002-003 & ECLIPTIC-COLD-ATTITUDE & 188.97693 & 4.9356900 & 1868 & 17 & MEDIUM8 & 0.295 \\
F115W & 01176-281-001 & PLCK-G191.24+62.04 & 161.17750 & 33.848170 & 2491 & 4 & MEDIUM8 & 0.259 \\
F115W & 01764-001-001 & J1007+2115 & 151.99277 & 21.258110 & 2802 & 9 & SHALLOW4 & 0.361 \\
F115W & 01176-131-001 & WFC3-ERS-FIELD & 53.176650 & -27.702200 & 3779 & 4 & MEDIUM8 & 0.224 \\
F115W & 01063-002-004 & ECLIPTIC-COLD-ATTITUDE & 188.97693 & 4.9356900 & 8718 & 17 & MEDIUM8 & 0.294 \\
F115W & 01180-011-001 & POINTINGTWO-C & 53.185210 & -27.785700 & 10994 & 4 & DEEP8 & 0.210 \\
F150W & 01869-004-002 & JWSTLYC-WPAPTCAT-COPY & 214.55198 & 52.482730 & 193 & 8 & BRIGHT1 & 0.159 \\
F150W & 01840-002-001 & J1211-0118 & 182.90463 & -1.3045800 & 344 & 4 & RAPID & 0.305 \\
F150W & 01448-007-001 & HIGHZODI-DOY117 & 129.97792 & 18.476690 & 451 & 3 & SHALLOW4 & 0.468 \\
F150W & 01063-006-001 & ECLIPTIC-COLD-ATTITUDE & 188.97693 & 4.9356900 & 623 & 17 & MEDIUM8 & 0.289 \\
F150W & 01840-008-001 & SDF-LBG-ID34 & 200.94065 & 27.547580 & 644 & 4 & BRIGHT1 & 0.216 \\
F150W & 01063-104-001 & ECLIPTIC-RA80 & 124.10089 & 19.231260 & 934 & 17 & SHALLOW4 & 0.350 \\
F150W & 01176-361-001 & TN-J1338-1942 & 204.60875 & -19.707780 & 1031 & 4 & SHALLOW4 & 0.324 \\
F150W & 04434-003-001 & GRB230307A & 60.858380 & -75.378550 & 1546 & 6 & SHALLOW4 & 0.177 \\
F150W & 01063-003-001 & ECLIPTIC-COLD-ATTITUDE & 188.97693 & 4.9356900 & 1868 & 17 & MEDIUM8 & 0.290 \\
F150W & 01063-003-002 & ECLIPTIC-COLD-ATTITUDE & 188.97693 & 4.9356900 & 2491 & 17 & MEDIUM8 & 0.292 \\
F150W & 01181-003-001 & GOODS-N-MEDIUM03 & 189.04655 & 62.261010 & 3092 & 6 & MEDIUM8 & 0.182 \\
F150W & 01813-005-001 & QUASAR-SDSS-J0129-0035 & 22.493750 & -0.5941700 & 7473 & 8 & MEDIUM8 & 0.295 \\
F150W & 01063-006-002 & ECLIPTIC-COLD-ATTITUDE & 188.97693 & 4.9356900 & 8718 & 17 & MEDIUM8 & 0.291 \\
F200W & 01840-043-001 & J0217-0208 & 34.340010 & -2.1479900 & 344 & 4 & RAPID & 0.211 \\
F200W & 01063-184-004 & RA80-RSCNC-AT-XCNC-OBS110 & 126.95833 & 33.734170 & 429 & 2 & BRIGHT2 & 0.332 \\
F200W & 01063-006-003 & ECLIPTIC-COLD-ATTITUDE & 188.97693 & 4.9356900 & 623 & 17 & MEDIUM8 & 0.227 \\
F200W & 01840-012-001 & COS-2987030247 & 150.12446 & 2.2173500 & 730 & 4 & BRIGHT1 & 0.219 \\
F200W & 01840-008-001 & SDF-LBG-ID34 & 200.94065 & 27.547580 & 816 & 4 & BRIGHT1 & 0.171 \\
F200W & 01063-182-001 & RA80-RSCNC-AT-BD+16-OBS110 & 130.82917 & 34.308330 & 1074 & 5 & BRIGHT2 & 0.271 \\
F200W & 01176-281-001 & PLCK-G191.24+62.04 & 161.17750 & 33.848170 & 2104 & 4 & SHALLOW4 & 0.199 \\
F200W & 01176-131-001 & WFC3-ERS-FIELD & 53.176650 & -27.702200 & 2491 & 4 & MEDIUM8 & 0.170 \\
F200W & 01181-003-001 & GOODS-N-MEDIUM03 & 189.04655 & 62.261010 & 3092 & 6 & MEDIUM8 & 0.143 \\
F200W & 01063-001-003 & ECLIPTIC-COLD-ATTITUDE & 188.97693 & 4.9356900 & 3736 & 18 & MEDIUM8 & 0.226 \\
F200W & 01063-006-004 & ECLIPTIC-COLD-ATTITUDE & 188.97693 & 4.9356900 & 8718 & 17 & MEDIUM8 & 0.228 \\
F277W & 01869-006-003 & JWSTLYC-SSA22APTCAT-COPY-1 & 334.30475 & 0.3158500 & 193 & 8 & BRIGHT1 & 0.132 \\
F277W & 01448-007-001 & HIGHZODI-DOY117 & 129.97792 & 18.476690 & 451 & 3 & SHALLOW4 & 0.225 \\
F277W & 01410-111-001 & ECLIPTIC-TARGET2-V2 & 128.54237 & 27.313680 & 537 & 1 & BRIGHT2 & 0.170 \\
F277W & 01840-015-001 & SXDF-NB1006-2 & 34.735570 & -5.3330200 & 816 & 4 & BRIGHT1 & 0.136 \\
F277W & 01727-151-001 & CWEBTILE-6-18 & 150.34412 & 1.8706200 & 1031 & 4 & SHALLOW4 & 0.130 \\
F277W & 01198-004-001 & LQAC-308-047-001 & 308.42568 & -47.395600 & 1804 & 4 & SHALLOW2 & 0.131 \\
F277W & 01176-131-001 & WFC3-ERS-FIELD & 53.176650 & -27.702200 & 2491 & 4 & MEDIUM8 & 0.103 \\
F277W & 01181-003-001 & GOODS-N-MEDIUM03 & 189.04655 & 62.261010 & 3092 & 6 & MEDIUM8 & 0.086 \\
F277W & 01180-011-001 & POINTINGTWO-C & 53.185210 & -27.785700 & 10994 & 4 & DEEP8 & 0.095 \\
F356W & 01840-015-001 & SXDF-NB1006-2 & 34.735570 & -5.3330200 & 730 & 4 & BRIGHT1 & 0.128 \\
F356W & 04204-018-001 & SDSSJ1010+5705 & 152.71311 & 57.091900 & 816 & 4 & BRIGHT1 & 0.095 \\
F356W & 04434-003-001 & GRB230307A & 60.858380 & -75.378550 & 1546 & 6 & SHALLOW4 & 0.095 \\
F356W & 01176-281-001 & PLCK-G191.24+62.04 & 161.17750 & 33.848170 & 1890 & 4 & SHALLOW4 & 0.114 \\
F356W & 01176-131-001 & WFC3-ERS-FIELD & 53.176650 & -27.702200 & 2491 & 4 & MEDIUM8 & 0.107 \\
F356W & 01181-003-001 & GOODS-N-MEDIUM03 & 189.04655 & 62.261010 & 3092 & 6 & MEDIUM8 & 0.086 \\
F356W & 01813-005-001 & QUASAR-SDSS-J0129-0035 & 22.493750 & -0.5941700 & 4982 & 8 & SHALLOW4 & 0.125 \\
F356W & 01180-007-001 & POINTINGONE-B & 53.177130 & -27.801650 & 12369 & 9 & DEEP8 & 0.023 \\
F410M & 01657-007-001 & J1211-0118 & 182.90463 & -1.3045800 & 601 & 4 & BRIGHT2 & 0.209 \\
F410M & 01572-001-002 & SPIDERWEB & 175.19917 & -26.489170 & 644 & 4 & BRIGHT1 & 0.191 \\
F410M & 02282-010-001 & WHL0137-08 & 24.354070 & -8.4564200 & 2104 & 4 & SHALLOW4 & 0.196 \\
F410M & 01176-281-001 & PLCK-G191.24+62.04 & 161.17750 & 33.848170 & 2491 & 4 & MEDIUM8 & 0.172 \\
F410M & 01181-003-001 & GOODS-N-MEDIUM03 & 189.04655 & 62.261010 & 3736 & 6 & MEDIUM8 & 0.137 \\
F410M & 01176-131-001 & WFC3-ERS-FIELD & 53.176650 & -27.702200 & 3779 & 4 & MEDIUM8 & 0.175 \\
F410M & 01180-011-001 & POINTINGTWO-C & 53.185210 & -27.785700 & 10994 & 4 & DEEP8 & 0.137 \\
F410M & 01180-007-001 & POINTINGONE-B & 53.177130 & -27.801650 & 12369 & 9 & DEEP8 & 0.138 \\
F444W & 01840-002-001 & J1211-0118 & 182.90463 & -1.3045800 & 344 & 4 & RAPID & 0.290 \\
F444W & 01448-007-001 & HIGHZODI-DOY117 & 129.97792 & 18.476690 & 451 & 3 & SHALLOW4 & 0.574 \\
F444W & 01063-006-001 & ECLIPTIC-COLD-ATTITUDE & 188.97693 & 4.9356900 & 623 & 17 & MEDIUM8 & 0.272 \\
F444W & 02362-105-001 & 130302 & 150.41769 & 2.4828400 & 773 & 4 & BRIGHT2 & 0.352 \\
F444W & 01063-182-001 & RA80-RSCNC-AT-BD+16-OBS110 & 130.82917 & 34.308330 & 1074 & 5 & BRIGHT2 & 0.443 \\
F444W & 02073-001-003 & DESJ0252-0503 & 43.069330 & -5.0588300 & 1256 & 6 & SHALLOW4 & 0.151 \\
F444W & 04445-003-001 & GRB230307A & 60.858430 & -75.378560 & 1804 & 7 & SHALLOW4 & 0.239 \\
F444W & 01199-005-006 & MACS-J1149.6+2223 & 177.38991 & 22.412710 & 2061 & 4 & MEDIUM8 & 0.415 \\
F444W & 01176-281-001 & PLCK-G191.24+62.04 & 161.17750 & 33.848170 & 2491 & 4 & MEDIUM8 & 0.293 \\
F444W & 01181-003-001 & GOODS-N-MEDIUM03 & 189.04655 & 62.261010 & 3092 & 6 & MEDIUM8 & 0.238 \\
F444W & 01176-131-001 & WFC3-ERS-FIELD & 53.176650 & -27.702200 & 3779 & 4 & MEDIUM8 & 0.306 \\
F444W & 01813-005-001 & QUASAR-SDSS-J0129-0035 & 22.493750 & -0.5941700 & 4982 & 8 & MEDIUM8 & 0.296 \\
F444W & 01635-026-003 & Z7OD-MOSAIC-OBS26 & 150.53345 & 2.0939900 & 6313 & 12 & SHALLOW4 & 0.414 \\
F444W & 01180-011-001 & POINTINGTWO-C & 53.185210 & -27.785700 & 10994 & 4 & DEEP8 & 0.235 \\
\enddata
\tablecomments{RA and Dec are in degrees, \texttt{EFFEXPTM} is in seconds, and Background is in MJy sr$^{-1}$. Backgrounds are the pre-subtraction sky measurements from \cite{ralph_paper}.}
\end{deluxetable*}

\begin{deluxetable*}{ccccccccccc}
\tabletypesize{\tiny}
\tablecaption{NIRCam Completeness Coefficients for $m_{50} = a(\log_{10}(e) - \langle \log_{10}(e) \rangle) + b(g - \langle g \rangle) + c$ \label{tab:coeff}}
\tablehead{
\colhead{$r_e$} & \colhead{$b$} & \colhead{} & \colhead{F090W} & \colhead{F115W} & \colhead{F150W} & \colhead{F200W} & \colhead{F277W} & \colhead{F356W} & \colhead{F410M} & \colhead{F444W}
}
\startdata
0\farcs01 & $-0.50\pm0.13$ & $a$ & $1.02\pm0.05$ & $1.58\pm0.07$ & $1.51\pm0.06$ & $1.26\pm0.09$ & $1.09\pm0.09$ & $0.92\pm0.09$ & $1.35\pm0.09$ & $1.14\pm0.06$ \\
 & & $c$ & $29.03\pm0.02$ & $28.52\pm0.04$ & $28.46\pm0.03$ & $28.54\pm0.04$ & $29.28\pm0.05$ & $29.20\pm0.04$ & $28.76\pm0.05$ & $28.78\pm0.03$ \\
0\farcs018 & $-0.51\pm0.13$ & $a$ & $1.01\pm0.06$ & $1.60\pm0.07$ & $1.53\pm0.06$ & $1.26\pm0.09$ & $1.13\pm0.09$ & $0.96\pm0.08$ & $1.32\pm0.09$ & $1.12\pm0.06$ \\
 & & $c$ & $29.00\pm0.02$ & $28.46\pm0.04$ & $28.40\pm0.03$ & $28.49\pm0.04$ & $29.24\pm0.05$ & $29.17\pm0.04$ & $28.74\pm0.05$ & $28.77\pm0.03$ \\
0\farcs032 & $-0.51\pm0.13$ & $a$ & $1.07\pm0.05$ & $1.59\pm0.07$ & $1.53\pm0.06$ & $1.24\pm0.09$ & $1.14\pm0.09$ & $1.02\pm0.08$ & $1.34\pm0.09$ & $1.13\pm0.06$ \\
 & & $c$ & $28.84\pm0.02$ & $28.31\pm0.04$ & $28.26\pm0.03$ & $28.36\pm0.04$ & $29.14\pm0.05$ & $29.09\pm0.04$ & $28.66\pm0.05$ & $28.68\pm0.03$ \\
0\farcs056 & $-0.52\pm0.13$ & $a$ & $1.02\pm0.06$ & $1.63\pm0.07$ & $1.52\pm0.06$ & $1.23\pm0.08$ & $1.25\pm0.10$ & $1.02\pm0.09$ & $1.33\pm0.09$ & $1.14\pm0.06$ \\
 & & $c$ & $28.56\pm0.02$ & $27.99\pm0.04$ & $27.95\pm0.03$ & $28.07\pm0.04$ & $28.96\pm0.05$ & $28.89\pm0.04$ & $28.45\pm0.05$ & $28.50\pm0.03$ \\
0\farcs1 & $-0.52\pm0.13$ & $a$ & $1.05\pm0.06$ & $1.62\pm0.07$ & $1.52\pm0.06$ & $1.24\pm0.08$ & $1.26\pm0.08$ & $1.01\pm0.08$ & $1.32\pm0.09$ & $1.14\pm0.06$ \\
 & & $c$ & $27.98\pm0.02$ & $27.43\pm0.04$ & $27.39\pm0.03$ & $27.54\pm0.04$ & $28.48\pm0.04$ & $28.52\pm0.04$ & $28.07\pm0.05$ & $28.14\pm0.03$ \\
0\farcs178 & $-0.52\pm0.13$ & $a$ & $0.99\pm0.06$ & $1.57\pm0.06$ & $1.53\pm0.07$ & $1.27\pm0.08$ & $1.32\pm0.10$ & $1.06\pm0.08$ & $1.30\pm0.08$ & $1.14\pm0.06$ \\
 & & $c$ & $27.22\pm0.02$ & $26.69\pm0.04$ & $26.63\pm0.04$ & $26.78\pm0.04$ & $27.81\pm0.05$ & $27.91\pm0.03$ & $27.47\pm0.04$ & $27.55\pm0.03$ \\
0\farcs316 & $-0.53\pm0.13$ & $a$ & $1.00\pm0.05$ & $1.55\pm0.07$ & $1.48\pm0.06$ & $1.23\pm0.10$ & $1.32\pm0.09$ & $1.09\pm0.07$ & $1.33\pm0.09$ & $1.12\pm0.06$ \\
 & & $c$ & $26.29\pm0.02$ & $25.78\pm0.04$ & $25.73\pm0.04$ & $25.89\pm0.05$ & $26.96\pm0.04$ & $27.06\pm0.03$ & $26.65\pm0.04$ & $26.74\pm0.03$ \\
0\farcs562 & $-0.46\pm0.15$ & $a$ & $1.03\pm0.06$ & $1.61\pm0.09$ & $1.52\pm0.07$ & $1.39\pm0.12$ & $1.16\pm0.08$ & $0.95\pm0.09$ & $1.27\pm0.08$ & $1.12\pm0.05$ \\
 & & $c$ & $25.26\pm0.02$ & $24.74\pm0.05$ & $24.67\pm0.04$ & $24.78\pm0.05$ & $25.89\pm0.04$ & $26.05\pm0.04$ & $25.62\pm0.04$ & $25.67\pm0.03$ \\
1\farcs0 & $-0.51\pm0.18$ & $a$ & $1.23\pm0.10$ & $1.57\pm0.08$ & $1.60\pm0.09$ & $1.52\pm0.15$ & $0.95\pm0.09$ & $0.81\pm0.13$ & $1.35\pm0.05$ & $1.03\pm0.08$ \\
 & & $c$ & $24.04\pm0.03$ & $23.49\pm0.04$ & $23.40\pm0.05$ & $23.46\pm0.07$ & $24.47\pm0.05$ & $24.67\pm0.05$ & $24.26\pm0.03$ & $24.43\pm0.04$ \\
\tableline
\multicolumn{3}{c}{$\langle \log_{10}(e) \rangle$} & 3.48 & 3.16 & 3.05 & 3.08 & 3.05 & 3.16 & 3.24 & 3.13 \\
\enddata
\tablecomments{$m_{50}$ is the 50\% completeness magnitude, $e$ is the exposure time in seconds, and $g$ is the background in $\text{MJy}\ \text{sr}^{-1}$. The constants $a$ (mag dex$^{-1}$), $b$ ($\text{mag}\ (\text{MJy}\ \text{sr}^{-1})^{-1}$), and $c$ (mag) are the fit parameters for the logarithmic exposure time, the linear background, and the intercept magnitude, respectively, following Equation \ref{eq4}. $b$ is fit once per $r_e$ across all 8 filters. $\langle \log_{10}(e) \rangle$ (dex) is the average of $\log_{10}(e)$ for each filter, and $\langle g \rangle = 0.230\ \text{MJy}\ \text{sr}^{-1}$ is the average background used for centering.}
\end{deluxetable*}

\end{document}